\documentclass[letterpaper]{article}

\usepackage[T1]{fontenc}
\usepackage{url}
\usepackage{geometry}
\usepackage{setspace}
\usepackage{amsmath}
\usepackage{amssymb}

\usepackage[articletitle=true]{achemso}

\usepackage{graphicx}
\usepackage{float}
\newfloat{scheme}{htbp}{los}
\floatname{scheme}{Scheme}
\floatname{chart}{Chart}
\newfloat{graph}{htbp}{loh}
\usepackage{chemformula} 
\usepackage[version = 4]{mhchem} 

\usepackage{authblk}
\author[a]{Subham Mahanti}
\author[b,c]{Poulomi Chakrabarty}
\author[b*]{Saurabh Lodha}

\affil[a]{\normalsize Centre for Sophisticated Instruments and Facilities (CSIF), Indian Institute of Technology Bombay, Mumbai, 400076, India}
\affil[b]{\normalsize Department of Electrical Engineering, Indian Institute of Technology Bombay, Mumbai, 400076, India}
\affil[c]{\normalsize Department of Computer Science and Engineering, Shiv Nadar University Chennai, Chennai, 603110, India}
\title{Engineering Asymmetric Schottky Barriers for Enhanced Hole-Initiated Avalanche Photodetection in Submicron WSe$_2$ FETs}
\date{\small*Email: slodha@ee.iitb.ac.in}
\begin{document}
\maketitle
\begin{abstract}
Avalanche multiplication provides high internal gain in photodetectors based on two-dimensional (2D) transition metal dichalcogenides, but it has mostly been studied for electron-initiated processes; hole-initiated avalanche remains largely unexplored. We use asymmetric platinum (Pt) and nickel (Ni) contacts to compare electron- and hole-initiated avalanche in submicron WSe$_2$ field-effect transistors (FETs) in the dark and under 670 nm illumination. With an ambipolar WSe$_2$ channel, the two contacts provide four carrier-injection configurations spanning low and high Schottky barriers. Higher injection barriers (Pt for electrons, Ni for holes) suppress dark current and improve optoelectronic performance. Hole injection from the Ni contact performs best, with a photoresponsivity of ${\sim}10^2$ A/W, a photogain of ${\sim}10^3$ and a lower-bound dark multiplication factor of ${\sim}10^5$ at room temperature, surpassing most reported 2D avalanche photodetectors (APDs). These insights into contact engineering and carrier multiplication pave the way for high-gain 2D APDs and their potential integration into quantum technologies.
\end{abstract}
\section*{Keywords}
Avalanche Photodetection, TMDCs, Quantum Technology, Contact Engineering, Schottky Barrier.

\newpage
Since their invention\cite{mckay1954avalanche}, avalanche photodetectors (APDs) have been widely adopted for their internal carrier multiplication, enabling high-sensitivity detection of weak optical signals and serving as a critical component in single-photon detectors\cite{APD_application_SPD1,APD_application_SPD2,APD_application_SPD3,APD_application_SPD4}, LiDAR\cite{APD_application_LiDAR1,APD_application_LiDAR2,APD_application_LiDAR3}, medical imaging\cite{APD_application_medical_imaging1,APD_application_medical_imaging2}, and astronomical imaging\cite{APD_application_astrophysics1,APD_application_astrophysics2}.
However, conventional PN-junction APDs based on Si, Ge, III–V semiconductors, and HgCdTe face several intrinsic challenges, such as high dark current\cite{DesignPropertiesofSiAPD,APD_application_SPD2}, low photogain\cite{Design_SiAPD_forLowlightdetection,IR_AvalanchePDto2Dmat}, high critical voltage\cite{DesignPropertiesofSiAPD,IR_AvalanchePDto2Dmat}, and, in certain cases, the need for low-temperature operation\cite{LopwtempAPD,Low-Temp-HighperfomranceHgCdTeAPD}. These limitations can constrain their performance and practical integration into next-generation low-light and high-sensitivity photodetection applications.
\\
Two-dimensional (2D) layered van der Waals (vdW) materials, particularly transition metal dichalcogenides (TMDCs), have emerged as promising candidates for optoelectronic applications due to their strong optical absorption, substantial band gap (${\sim}1$–$2$ eV), layer-dependent band structure, and excellent electrostatic tunability\cite{abin_wse2_res2,Kartikey_optoelectricalreview,Sayantan_WSe2_PN_lateral,Srilagna,Poulomi_ws2}.
Leveraging these unique properties, along with impact-ionization-driven carrier multiplication under high electric fields\cite{Szebook}, researchers have demonstrated avalanche photodetection in a variety of 2D materials
using Schottky-barrier\cite{An-Atomically-Layered-InSe-Avalanche-Photodetector,BPavalanchepaper,Ultrasensitive-photodetection}, homojunction\cite{RT-lowthresold-wse2_stepwise} and heterojunction APDs\cite{MoS2WSe2HSavalanche}. However, challenges related to high dark current, low multiplication factor, fabrication complexity and scalability still remain.\\
Because stable PN or PIN junctions are difficult to form in 2D TMDCs without substitutional doping, Schottky barriers\cite{What-is-a-schottkybrrier,Szebook} at the metal contacts with the 2D channel play a crucial role in controlling the dark current as well as the photocurrent in 2D-material-based FETs\cite{contactengg_NaveenKausik_MoS2_TiO2_Slodha,contactenggfor2Dmaterials-SDas,contactengg_MoS2_Sc_SDas,contactengg_NaveenKausik_MoS2_Slodha,2Dmatfornanoelectronics_book}. Researchers have shown avalanche breakdown at these junctions under high electric fields, leading to impact-ionization-driven multiplicative gain of current\cite{Channel-Length-Modulated,Ultrasensitive-photodetection,An-Atomically-Layered-InSe-Avalanche-Photodetector,Bilateral-Geiger-mode-avalanche-in-InSe-Schottky-photodiodes,BPavalanchepaper,ReSe2avlanche}. By engineering the contact metal work function to establish a high Schottky contact barrier, tunneling current into the channel can be reduced\cite{contactenggfor2Dmaterials-SDas}, thereby lowering dark currents\cite{Achieving-a-Noise-Limit-with-a-Few-layer-WSe2-Avalanche,Bilateral-Geiger-mode-avalanche-in-InSe-Schottky-photodiodes}.
A systematic comparative analysis of the optoelectronic properties of 2D APDs with respect to the injected carrier type and the contact barrier is lacking. While similar comparisons have been reported for Si-based devices\cite{Hole-Injection-TypeandElectron-Injection-TypeSiliconAvalanche}, such comparisons have not been reported for 2D-material-based avalanche field-effect transistors (AFETs).
Among the various 2D TMDCs, ambipolar charge transport characteristics\cite{WSe2-field-effect-transistorswithenhanced,Sayantan_WSe2_PN_lateral} and superior optoelectronic properties in the visible range of the electromagnetic spectrum\cite{Kartikey_optoelectricalreview} make WSe$_2$-based 2D FETs a good platform for a comparative study of electron- and hole-based avalanche physics\cite{Channel-Length-Modulated,Achieving-a-Noise-Limit-with-a-Few-layer-WSe2-Avalanche}.
\newline
In this work, to investigate the role of carrier type and contact barrier in AFET-based avalanche photodetection, we have comparatively studied electron- and hole-initiated avalanche processes in a submicron WSe$_2$ AFET with an asymmetric contact-metal configuration\cite{Channel-Length-Modulated}. Two contact metals with different work functions, Pt ($\Phi_{\text{m}}\approx 5.9~\text{eV}$) and Ni ($\Phi_{\text{m}}\approx 5.0~\text{eV}$)\cite{contactengg_MoS2_Sc_SDas}, were selected to achieve different Schottky barriers at the metal--WSe$_2$ interfaces\cite{Achieving-a-Noise-Limit-with-a-Few-layer-WSe2-Avalanche,Szebook}. Electron (e)- and hole (h)-driven avalanche was realized by changing the injection terminal (Pt/Ni) and using the ambipolarity of the WSe$_2$ channel. 
Figure 1 presents the device schematic, physical characterization, and band diagrams showing the asymmetric Schottky barriers at the two metal--WSe$_2$ interfaces. The dark I–V characteristics of the WSe$_2$ AFET are presented in Figure 2, while the optoelectronic characteristics are shown in Figure 3. The extracted figures of merit as a function of laser power are summarized in Figure 4 along with performance benchmarking.\\
Our study reveals that Ni-injected hole avalanche (Ni-h) exhibits significantly enhanced optoelectronic performance, achieving high photoresponsivity (${\sim}10^2$ A/W), large photogain (${\sim}10^3$), and a multiplication factor approaching ${\sim}10^5$, outperforming the other investigated injection configurations. These findings provide deeper insight into carrier transport and impact ionization physics in 2D AFETs, while also highlighting the importance of contact engineering for scalable high-performance avalanche photodetectors targeting next-generation quantum and optoelectronic technologies.
\begin{figure}[H]
\centerline{\includegraphics[scale=1]{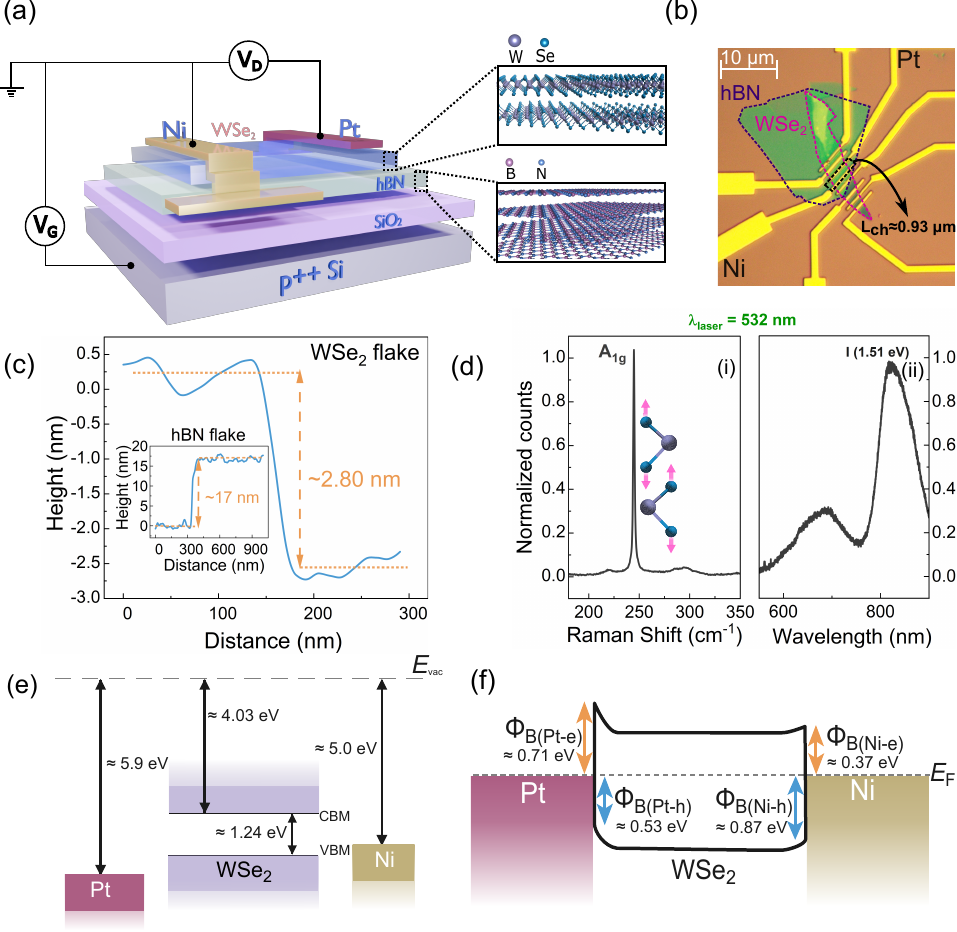}}
\caption{\textbf{Device schematic, physical characterization and band diagram.} (a) Device schematic showing the WSe$_2$ channel, asymmetric Schottky metal contacts and electrical connections. (b) Optical microscope image of the AFET; the scale bar is 10 $\mu$m. (c) Thickness of the WSe$_2$ flake. The inset shows the thickness of the underlying hBN flake. (d) (i) Raman and (ii) photoluminescence (PL) spectra of the WSe$_2$ flake under 532 nm laser excitation, showing the out-of-plane A$_{\text{1g}}$ phonon mode (with its vibrational schematic) in (i) and the indirect-gap emission peak I in (ii). (e) Band alignment of the channel and the contacts based on theoretical values\cite{abin_wse2_res2,contactengg_MoS2_Sc_SDas}. (f) Schematic band diagram at equilibrium with no applied bias. The Schottky barrier heights shown were determined experimentally from the dark output characteristics (Section 4 of the Supporting Information).}
\label{Figure1}
\end{figure}

Figure 1a shows the schematic of the AFET with electrical connections. WSe$_2$ and hBN flakes were mechanically exfoliated using Scotch tape and transferred onto a Si/SiO$_2$ (285 nm) substrate. The detailed fabrication flow is provided in Section 1 of the Supporting Information. Owing to the absence of dangling bonds, weaker surface scattering and a low-trap-density interface with WSe$_2$, hBN was chosen as a second dielectric on top of SiO$_2$\cite{Ultrasensitive-photodetection}. The optical microscope image of the device is shown in Figure 1b. The fabricated WSe$_2$ device has a channel length, $L_{\text{ch}} \approx 0.93~\mu\text{m}$, and a channel width, $W_{\text{ch}} \approx 4.73~\mu\text{m}$. The WSe$_2$ flake thickness was measured to be $\approx$2.8 nm (3--4 layers) using an atomic force microscope (Asylum Research, Oxford Instruments) as shown in Figure 1c, and the underlying hBN flake was $\approx$17 nm thick (inset of Figure 1c; see Section 3 of the Supporting Information). Figure 1d(i) shows the Raman spectrum of the WSe$_2$ flake under 532 nm laser excitation. The dominant peak at $\approx$244~cm$^{-1}$ is assigned to the characteristic out-of-plane A$_{\text{1g}}$ phonon mode of WSe$_2$, which is nearly degenerate with the in-plane E$^{1}_{\text{2g}}$ mode\cite{Raman,abin_wse2_res2}. The weak feature near 308~cm$^{-1}$ (B$^{1}_{\text{2g}}$), which is absent in monolayers, further confirms that the flake is multilayer\cite{Raman}. The photoluminescence (PL) spectrum of the same flake (Figure 1d(ii)) is dominated by an emission peak I at $\approx$822 nm (1.51 eV), which we attribute to the phonon-assisted indirect-gap transition of few-layer WSe$_2$; this peak lies between the values reported for bilayer ($\approx$810 nm) and thicker multilayer WSe$_2$ ($\approx$855--910 nm)\cite{Zhao_ACSNano2013,abin_wse2_res2}, consistent with the few-layer thickness measured by atomic force microscopy.
\newline 
The difference between the metal work function ($\Phi_{\text{m}}$) and the WSe$_2$ electron affinity ($\chi$) results in Schottky-type behavior at the contacts\cite{challenged2Dfet,wse2metal_charecteristics,Sayantan_WSe2_PN_lateral}. The relative Schottky barrier heights for electrons and holes therefore determine the dominant carrier type and injection efficiency into the WSe$_2$ channel\cite{WSe2-field-effect-transistorswithenhanced}. Figure 1e shows the band alignment of the metals (Pt, $\Phi_{\text{m}}\approx 5.9~\text{eV}$ and Ni, $\Phi_{\text{m}}\approx 5.0~\text{eV}$) and the semiconductor (WSe$_2$, $\text{indirect band gap,}~E_g \approx 1.24~\text{eV}~\text{and}~\chi\approx4.03~\text{eV}$) based on theoretical values\cite{abin_wse2_res2,contactengg_MoS2_Sc_SDas}. Because of the higher work function of Pt compared with Ni, the Schottky barrier height for electrons at the Pt--WSe$_2$ interface ($\Phi_{\text{B(Pt-e)}}=0.71$~eV) is higher than that at the Ni--WSe$_2$ interface ($\Phi_{\text{B(Ni-e)}}=0.37$~eV), and vice versa for holes\cite{Achieving-a-Noise-Limit-with-a-Few-layer-WSe2-Avalanche,Szebook} ($\Phi_{\text{B(Pt-h)}}=0.53$~eV and $\Phi_{\text{B(Ni-h)}}=0.87$~eV). These effective values were extracted from the dark output characteristics (see Section 4 of the Supporting Information); they deviate from the theoretical Schottky--Mott barrier values ($\Phi_{\text{m}}-\chi$) because of partial Fermi-level pinning at the metal/WSe$_2$ interfaces, which weakens the dependence of the barrier height on the metal work function\cite{gong2014pinning,liu2018schottkymott}. The corresponding band diagram at zero bias is shown in Figure 1f. These asymmetric Schottky barriers lead to a difference in the channel current (see also Section 5 of the Supporting Information). This is seen in Figure 2a, which shows the $I_{\text{DS}}$--$V_{\text{DS}}$ plot. The rectifying characteristic is a combined result of the Schottky barriers and depletion regions formed at the metal-semiconductor interfaces\cite{Bilateral-Geiger-mode-avalanche-in-InSe-Schottky-photodiodes}. The rectification ratio (RR) of this device is of the order of 10$^3$.\\
\begin{figure}[H]
\centerline{\includegraphics[scale=1]{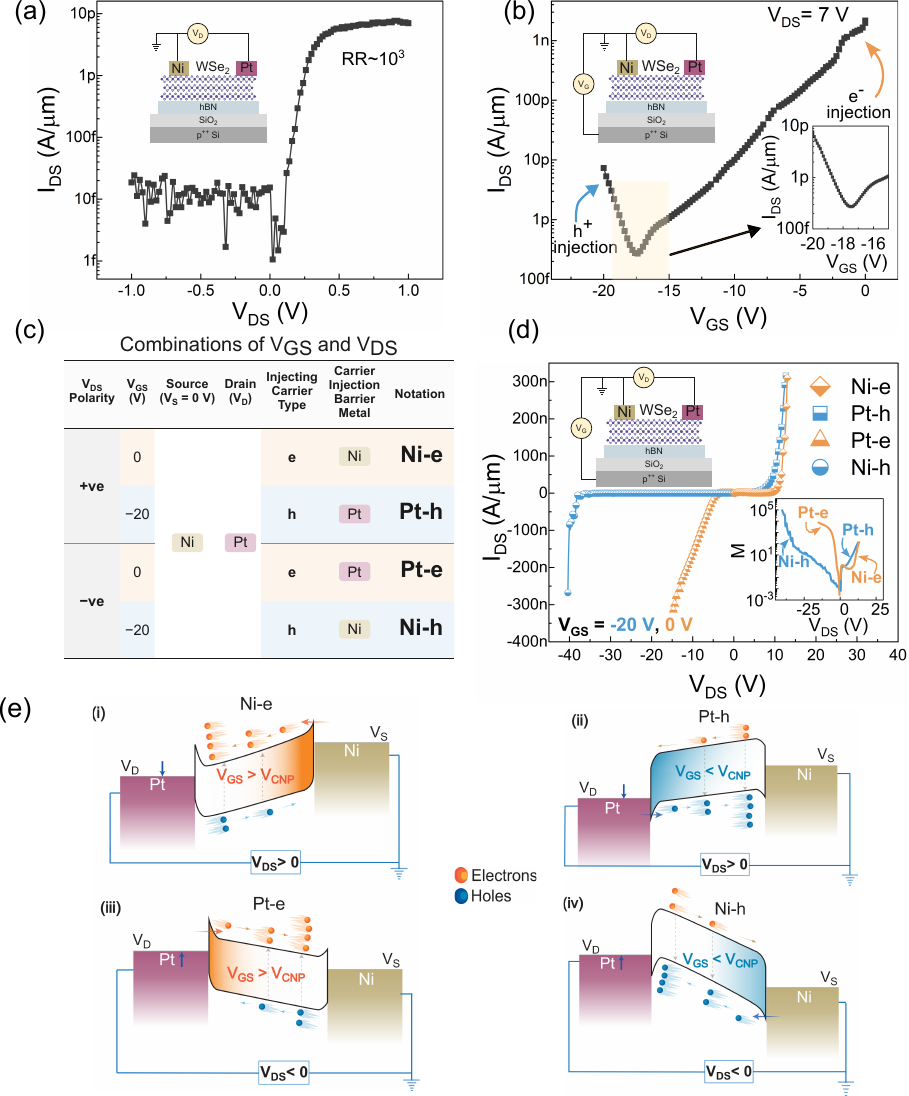}}
\caption{\textbf{Dark I--V characterization of the Ni/WSe$_2$/Pt AFET.} (a) Two-terminal dark current with the gate floating. The 2D schematic shows the AFET with its electrical connections. (b) Transfer characteristics at $V_{\text{DS}}$ = 7 V. The 2D schematic shows the AFET with its electrical connections, and the inset is an enlarged view of the same curve near the current minimum. (c) Table of various $V_{\text{DS}}$ – $V_{\text{GS}}$  combinations used to inject  electrons and holes from the contacts along with their notations. (d) Output characteristics of the AFET in four different $V_{\text{DS}}$ – $V_{\text{GS}}$  combinations (Ni-e, Pt-h, Pt-e and Ni-h) at room temperature. The inset shows the multiplication factor $(M)$ as a function of $V_{\text{DS}}$, and the 2D schematic shows the AFET with its electrical connections. (e) Band diagrams of the device at four different $V_{\text{DS}}$ – $V_{\text{GS}}$ combinations along with their notations: (i) Ni-e, (ii) Pt-h, (iii) Pt-e and (iv) Ni-h. $V_{\text{CNP}}$ is the gate voltage at the charge neutrality point (current minimum in (b)).}
\label{Figure2}
\end{figure}
The transfer characteristic of the device under dark conditions is shown in Figure 2b and exhibits ambipolar charge transport\cite{Sayantan_WSe2_PN_lateral,Channel-Length-Modulated}. A relatively high $V_{\text{DS}}$ ($V_{\text{DS}}=7~\text{V}$) was chosen to ensure substantial carrier injection from both contacts (see Section 6 of the Supporting Information). The expected asymmetry in the transfer curve, due to the Schottky barrier height difference at the metal--WSe$_2$ interfaces, is also observed, as can be seen in the inset of Figure 2b. Two points on the ambipolar transfer curve were chosen to study the electron and hole injection mechanisms ($V_{\text{GS}}=-20~\text{V}$ for hole injection and $V_{\text{GS}}=0~\text{V}$ for electron injection), on either side of the charge neutrality point ($V_{\text{CNP}} \approx -17.5~\text{V}$, the gate voltage at the current minimum in Figure 2b). The Pt (drain) contact was biased in both polarities, while the Ni (source) contact was always kept at ground. These combinations of $V_{\text{DS}}$ and $V_{\text{GS}}$ give rise to four distinct cases based on the majority carrier and the Schottky barrier, which are tabulated in Figure 2c.
Under a sufficiently strong electric field, the carriers acquire enough kinetic energy to cause impact ionization, generating additional electron–hole pairs and thus leading to a multiplicative avalanche gain in the channel.
Unlike in PN-junction-based avalanche photodiodes, avalanche in Schottky junction AFETs occurs because of Schottky barrier thinning due to a high drain voltage\cite{Ultrasensitive-photodetection,An-Atomically-Layered-InSe-Avalanche-Photodetector} (see Section 7 of the Supporting Information). This increases carrier tunneling into the channel, and under a strong electric field, impact ionization starts, leading to avalanche multiplication and a sharp increase in current. To investigate the avalanche breakdown of the device, we measured $I_{\text{DS}}$ at relatively high $V_{\text{DS}}$ levels (${\sim}13$--$40~\text{V}$)\cite{Ultrasensitive-photodetection}. A current compliance limit of 1.5 $\mu$A was applied to prevent thermal breakdown induced by Joule heating\cite{Ultrasensitive-photodetection}. Figure 2d shows the $I_{\text{DS}}-V_{\text{DS}}$ characteristics, demonstrating avalanche multiplication for the four distinct cases (Ni-e, Pt-h, Pt-e and Ni-h); the corresponding gate leakage current is given in Section 8 of the Supporting Information.
\\
Avalanche multiplication is quantified by the charge carrier multiplication factor ($M$), expressed as\cite{Mos2nanoscrollpaper}:
\begin{equation}
M(V_{\text{DS}}) = \frac{I_{\text{DS}}(V_{\text{DS}})}{I_{\text{DS,sat}}}
\end{equation}
Here, $I_{\text{DS,sat}}$ is the saturation current, taken as the mean current over a $V_{\text{DS}}$ window in the saturation region; the reported trends are robust to the choice of this window (see Section 24 of the Supporting Information). Unlike the other three cases, Pt-e does not show a clear saturation plateau, so its $I_{\text{DS,sat}}$ was taken from the relatively flat shoulder that precedes the steep rise in current (see Section 10 of the Supporting Information). 

According to Lee and co-workers\cite{Lee.PhysRev.134.A761} and Miller\cite{Miller.PhysRev.105.1246}, $M$ can also be described empirically as:
\begin{equation}
M(V_{\text{DS}}) = \frac{1}{1-\left( \frac{V_{\text{DS}}}{V_{\text{cr}}} \right)^{n}}
\end{equation}
where $V_{\text{cr}}$ is the critical voltage, defined as the voltage at which $M\to\infty$, and $n$ is the ionization index obtained from experimental data.
The inset of Figure 2d shows the multiplication factor $(M)$ as a function of drain voltage, providing direct evidence of impact ionization ($M>1$) for all four cases. The maximum $M$ ($M_{\text{max}}$) under dark conditions in the Ni-h case is found to be $1.16\times10^5$, compared with $7.32\times10^3$ for the Pt-e case and ${\sim}10^2$ for the Pt-h and Ni-e cases. A higher Schottky barrier leads to a lower tunneling current\cite{contactenggfor2Dmaterials-SDas} and hence to a lower $I_{\text{DS,sat}}$, which explains the difference and trend in the multiplication factors. Since the current is limited by the 1.5~$\mu$A compliance to protect the device, the reported $M_{\text{max}}$ values are lower bounds; without this limit, $M$ would continue to rise. Even at $0.9|V_{\text{cr}}|$, where the current is well below the compliance, $M$ exceeds $10^{3}$ for the Ni-h case in the dark and at $P_{\text{laser}}\leq13.1$~nW (see Section 9 of the Supporting Information). The corresponding energy band diagrams for each of the four cases under avalanche conditions ($V_{\text{GS}} > V_{\text{CNP}}$ for electron and $V_{\text{GS}} < V_{\text{CNP}}$ for hole injection, and $V_{\text{DS}} \approx V_{\text{cr}}$) are also provided in Figure 2e to illustrate the carrier multiplication mechanism.  
The critical voltage ($V_\text{cr}$) is a crucial parameter for any AFET. In our device under dark conditions, we have extracted $V_\text{cr}$ to be $-$40.95 V for the Ni-h case, $-$21.70 V for Pt-e, 15.93 V for Pt-h and  14.39 V for the Ni-e case\cite{Channel-Length-Modulated} (see Sections 10 and 11 of the Supporting Information). In this device, $|V_\text{cr}|$ and, broadly, $M_{\text{max}}$ (inset of Figure 2d) both follow the order of the injecting Schottky barrier height. To verify the reproducibility of the avalanche mechanism, dark measurements were repeated on a similar device with $L_{\text{ch}} \approx 0.73~\mu\text{m}$ (see Sections 11 and 12 of the Supporting Information). In the second device, $M_{\text{max}}$ follows the same trend across the four injection configurations, whereas the order of $|V_\text{cr}|$ differs, indicating that $V_\text{cr}$ also depends on device-specific factors such as the quality of the metal/WSe$_2$ interface (e.g., Fermi-level pinning and interface traps) and the channel length\cite{Channel-Length-Modulated,Achieving-a-Noise-Limit-with-a-Few-layer-WSe2-Avalanche}.
\newline
To understand the optoelectronic characteristics of the AFET, the device was illuminated with a 670 nm laser at varying optical powers (see Sections 2 and 13 of the Supporting Information). As a result of optical illumination, excess electron-hole pairs (EHPs) are generated. These EHPs similarly induce avalanche at high electric fields, causing a rapid increase in current. This can be visualized in Figure 3a for Ni-h, where the output characteristics of the device are plotted for various powers (0--957 nW) of laser illumination (see Section 14 of the Supporting Information). With increasing laser power (from 0 to 957 nW), $I_{\text{DS,sat}}$ increases by a factor of ${\sim}10^3$. This reduces the multiplication factor, as can be seen in Figure 3b.
\begin{figure}[H]
\centerline{\includegraphics[scale=1]{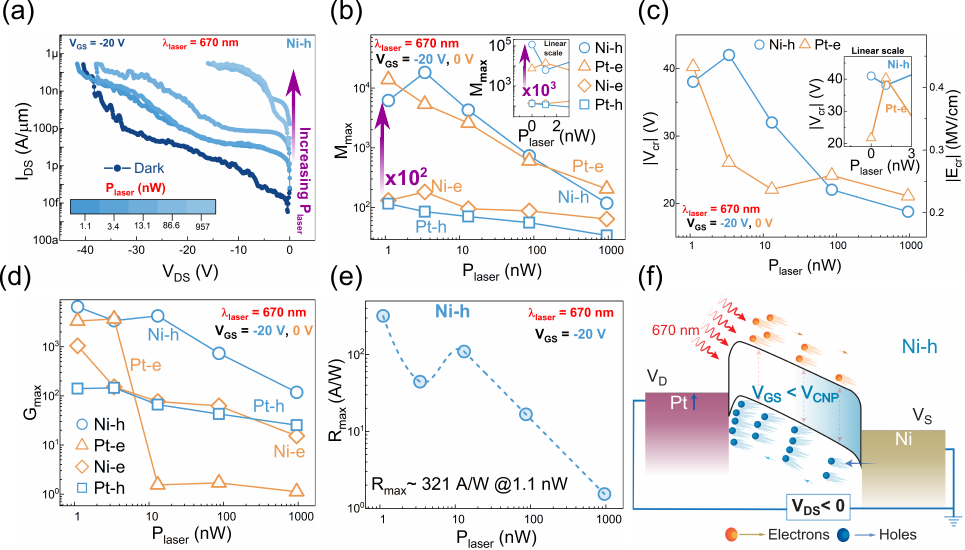}}
\caption{\textbf{Optoelectronic characterization of the AFET.} (a) Output characteristics of the AFET in the Ni-h configuration ($V_{\text{GS}}=-20~\text{V}$), showing the AFET’s response as a function of laser power (0--957 nW) at 670 nm wavelength, demonstrating avalanche photodetection. (b) Maximum multiplication factor ($M_{\text{max}}$) as a function of laser power (1.1--957 nW). Inset is an enlarged version of the same plot with the x-axis on a linear scale, including the dark (0 nW) data. Arrows indicate the enhancement of $M_{\text{max}}$ for Ni-h over the Pt-h and Ni-e cases. (c) Critical voltage ($|V_{\text{cr}}|$, left axis) and corresponding critical field ($|E_{\text{cr}}| = |V_{\text{cr}}|/L_{\text{ch}}$, right axis) as a function of laser power (1.1--957 nW) for the Ni-h ($V_{\text{GS}}=-20~\text{V}$) and Pt-e ($V_{\text{GS}}=0~\text{V}$) cases. Inset is an enlarged plot of the same with the x-axis on a linear scale, including the dark (0 nW) $|V_{\text{cr}}|$ values. (d) Maximum photogain ($G_{\text{max}}$) as a function of laser power (1.1--957 nW) for all four operational cases. (e) Maximum photoresponsivity ($R_{\text{max}}$) of the AFET as a function of laser power (1.1--957 nW) for the Ni-h case ($V_{\text{GS}} = -20$ V) at $670$ nm wavelength. (f) Band diagram of the AFET for the Ni-h case under 670 nm laser illumination during avalanche.}
\label{Figure3}
\end{figure}
Since laser illumination generates additional carriers directly in the channel, the onset of impact ionization occurs more easily\cite{Ultrasensitive-photodetection}. As a result, the absolute value of the critical voltage ($|V_\text{cr}|$) for the Ni-h case decreases with increasing laser power, from $40.95$ V (dark) to $18.77$ V (957 nW), as can be seen in Figure 3c. The small deviations from this trend are attributed to the stochastic nature of impact ionization\cite{mcintyre1966_multiplication_noise}.
\\
Photogain (\(G\)) and photoresponsivity ($R$) of an APD can be defined as\cite{BPavalanchepaper,NoisecharGaAsAPDs,MoS2WSe2HSavalanche,ReSe2avlanche}: 
\begin{equation}
   G(V_{\text{DS}}) = \frac{I_{\text{light}}(V_{\text{DS}}) - I_{\text{dark}}(V_{\text{DS}})}
   {I_{\text{light,sat}} - I_{\text{dark,sat}}}
\end{equation}
\begin{equation}
    R(V_{\text{DS}}) = \frac{I_{\text{light}}(V_{\text{DS}}) - I_{\text{dark}}(V_{\text{DS}})}{P_{\text{laser}}},
\end{equation}
where $P_{\text{laser}}$ is the incident laser power. $G$, as defined by Eq.~(3), quantifies the avalanche multiplication of the photocurrent.
Figure 3d shows the variation of the maximum photogain (\(G_{\text{max}}\)) with laser power ($P_{\text{laser}}$). For the Ni-h case, \(G_{\text{max}}\) is the highest ($6.5\times10^{3}$ for 1.1 nW laser power) among all combinations and decreases as the laser power increases ($1.2\times10^{2}$ for 957 nW laser power) due to the increase in $I_{\text{DS,sat}}$. As with $M_{\text{max}}$, since the current is limited by the 1.5~$\mu$A compliance, the reported $G_{\text{max}}$ values are lower bounds (see Section 9 of the Supporting Information). For the Pt-e case, we observe a sharp decrease in \(G_{\text{max}}\) by three orders of magnitude as we increase $P_{\text{laser}}$. We attribute this drop to avalanche-aided filling of deep electron trap states at the Pt--WSe$_2$ interface\cite{TrapasssitedNPC,NPC_review}. As shown in Figure S14(c) (Supporting Information, Section 14), these deep traps are filled when the photogenerated EHPs initiate the impact ionization process, leading to a decrease in the photogenerated current ($I_{\text{light}}$). Likely for the same reason, $|V_{\text{cr}}|$ of the Pt-e case increases from 21.70~V in the dark to 40.28~V at 1.1~nW (inset of Figure 3c) and returns to 22.08~V at 13.1~nW, close to its dark value, where $G_{\text{max}}$ drops sharply (Figure 3d).
\\
The maximum photoresponsivity ($R_{\text{max}}$) of the AFET for the Ni-h case, i.e., the highest photoresponsivity attained at high $V_{\text{DS}}$, is plotted in Figure 3e as a function of laser power ($P_{\text{laser}}$). $R_{\text{max}}$ reaches 321 A/W at the lowest laser power of 1.1 nW and decreases overall with increasing laser power.
At $P_{\text{laser}}\geq13.1$~nW, $R_{\text{max}}$ is limited by the 1.5~$\mu$A compliance ($R_{\text{max}}\approx I_{\text{comp}}/P_{\text{laser}}$), so the values at these powers are lower bounds (see Section 9 of the Supporting Information). At 1.1 and 3.4~nW, $R_{\text{max}}$ is not limited by the compliance; this includes the highest photoresponsivity of the AFET, 321~A/W at 1.1~nW. At this power, the shot-noise-limited specific detectivity reaches $1.37\times10^{12}$~Jones (see Section 15 of the Supporting Information).
Figure 3f shows the band diagram under 670 nm laser illumination for the Ni-h case during avalanche. To check the reproducibility of the optoelectronic response of the AFET, the same measurements were repeated on a similar device with the same architecture and $L_{\text{ch}} \approx 0.76~\mu\text{m}$ (see Section 16 of the Supporting Information).
\\
The ionization coefficient for electrons, $\alpha_e(E_{\text{DS}})$, represents the average number of electron–hole pairs generated by an electron while traveling a unit distance in the direction of the applied electric field \((E_{\text{DS}})\)\cite{Szebook,miller1955avalanche,mckay1954avalanche}. Likewise, $\alpha_h(E_{\text{DS}})$ describes the corresponding ionization coefficient for holes.
$\alpha_{\text{e,h}}(E_{\text{DS}})$ can be extracted from the measured $M$ using the following equation\cite{Channel-Length-Modulated}:
\begin{equation}
\alpha_{\text{e,h}}(E_{\text{DS}})=\frac{1}{L_{\text{ch}}}\left(1-\frac{1}{M}\right)
\end{equation}
assuming the electric field is almost uniform in the channel (see Section 17 of the Supporting Information for details). Since $1-1/M<1$, this equation bounds $\alpha_{\text{e,h}}$ by $1/L_{\text{ch}}$; $\alpha_{\text{e,h}}$ was therefore evaluated only from the measured $M$, and the Shockley model given in Eq. (6) below was fitted where $\alpha_{\text{e,h}}$ rises with the field ($1.1<M<10$). Figure 4a shows the variation of $\alpha_h$ with the applied electric field across various laser powers (0--957 nW) for the Ni-h case.  It is evident that $\alpha_{\text{h}}$ is dependent on the applied electric field ($E_{\text{DS}}$), and that with increasing laser power the rise of $\alpha_{\text{h}}$ shifts to lower fields, consistent with the decrease in $|V_{\text{cr}}|$ (Figure 3c). The Shockley model, which has been extensively used in the literature to characterize impact ionization rates of avalanche phenomena\cite{Shockley_model_alpha,Achieving-a-Noise-Limit-with-a-Few-layer-WSe2-Avalanche,Channel-Length-Modulated}, is given by:
\begin{equation}
\alpha_{\text{e,h}}
=
\alpha_{\text{e,h}}^{\infty}
\exp\left(
-\frac{\beta_{\text{e,h}}}{E_{\text{DS}}}
\right)
\end{equation}
where the subscripts e and h denote electrons and holes, respectively, and \(\alpha_{\text{e,h}}^{\infty}\), \(\beta_{\text{e,h}}\) are fitting parameters ($\alpha^{\infty}_{\text{e,h}}$ being the ionization coefficient extrapolated to infinite electric field). Figure 4b shows the ionization coefficients as a function of electric field under dark conditions for the Ni-h and Pt-e cases. The extracted ionization coefficients follow the Shockley model in the fitted range, as shown by the fitted lines in Figures 4a and 4b, with 
$\alpha_{\text{h}}(\text{dark}) = 7.91\times10^{4}\exp\left(-\frac{4.80\times10^{5}}{E_{\text{DS}}}\right)$ and $\alpha_{\text{e}}(\text{dark})=2.52 \times 10^{5} \exp\left( -\frac{1.06 \times 10^{5}}{E_{\text{DS}}} \right)$
(see Sections 18 and 19 of the Supporting Information).
It can be seen that electron-initiated multiplication (Pt-e) sets in at a much lower field than hole-initiated multiplication (Ni-h), indicating that electrons ionize more readily than holes, similar to Si\cite{EandHimpactionization_in_Si}. For Pt-e, the extracted $\alpha_{\text{e}}$ is an effective value that may also include contributions from enhanced injection through the thinning Pt barrier and from trap filling at the Pt--WSe$_2$ interface (see Sections 7 and 24 of the Supporting Information). From the extracted values of $\beta_{\text{e,h}}$, we can estimate the optical-phonon mean free path\cite{Shockley_model_alpha}, $\lambda_{\text{e,h}}$, of carriers in the channel (the detailed procedure is given in Section 20 of the Supporting Information). Under dark conditions, $\lambda_{\text{e}}=178$~nm for electrons (Pt-e) and $\lambda_{\text{h}}=38.2$~nm for holes (Ni-h), reflecting the lower field required for electron-initiated multiplication; both values are of the same order as the optical-phonon mean free paths reported for few-layer WSe$_2$\cite{Achieving-a-Noise-Limit-with-a-Few-layer-WSe2-Avalanche}. The same trend, $\lambda_{\text{e}} > \lambda_{\text{h}}$, is also observed in the second device with $L_{\text{ch}} \approx 0.73~\mu$m (Section 11 of the Supporting Information). The variation of $\lambda_{\text{e,h}}$ with laser power is shown in Figure 4c: $\lambda_{\text{e}}$ remains between 197 and 313~nm, whereas $\lambda_{\text{h}}$ stays close to its dark value up to 13.1~nW and increases to 161--185~nm at higher laser powers.
The extracted $\alpha_{\text{e,h}}^{\infty}$ as a function of laser power is shown in Figure S20 (Supporting Information, Section 21): under illumination, $\alpha_{\text{e}}^{\infty}$ decreases by about an order of magnitude, which may be related to the trap filling in the Pt-e case discussed earlier, whereas $\alpha_{\text{h}}^{\infty}$ remains between $5.7\times10^{4}$ and $2.2\times10^{5}$~cm$^{-1}$, so that from 13.1~nW onward $\alpha_{\text{h}}^{\infty}$ exceeds $\alpha_{\text{e}}^{\infty}$. 
\begin{figure}[H]
\centerline{\includegraphics[scale=1]{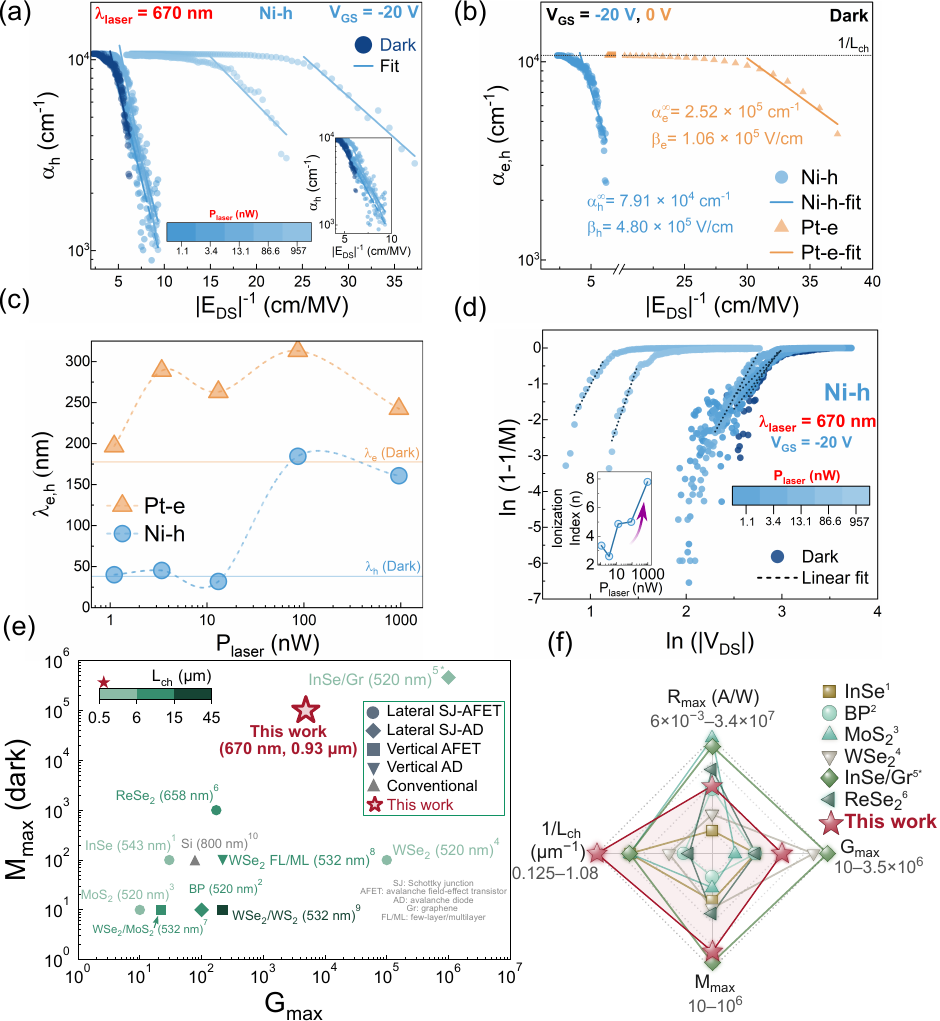}}
\caption{\textbf{Ionization coefficients and benchmarking of the AFET.} (a) Hole ionization coefficient ($\alpha_{\text{h}}$), calculated from the measured $M$, as a function of the inverse of the electric field for increasing laser powers (0--957 nW) for the Ni-h case; solid lines are Shockley fits over the rising part ($1.1<M<10$). Inset: enlarged view of the dark to 13.1 nW curves. (b) Ionization coefficients under no illumination for the Ni-h ($\alpha_{\text{h}}$) and Pt-e ($\alpha_{\text{e}}$) cases, along with the Shockley fits and fitted parameters; the dotted line marks the upper bound $1/L_{\text{ch}}$. (c) Optical-phonon mean free path ($\lambda_{\text{e,h}}$) as a function of laser power (1.1--957 nW) for the Pt-e and Ni-h cases; horizontal lines mark the dark values. (d) $\ln\left(1 - \frac{1}{M}\right)$ vs. $\ln(\vert{}V_{\text{DS}}\vert{})$ as a function of laser power (0--957 nW); the slope of each curve gives the ionization index ($n$), which is plotted in the inset as a function of laser power (1.1--957 nW), for the Ni-h case. (e) Maximum multiplication factor ($M_{\text{max}}\text{(dark)}$) versus maximum photogain ($G_{\text{max}}$) of reported 2D avalanche photodetectors. (f) Figures of merit of lateral Schottky-junction avalanche photodetectors and this work; axes are logarithmic, from the lowest value at the innermost ring to the highest at the outermost ring. References in (e) and (f): 1~\cite{An-Atomically-Layered-InSe-Avalanche-Photodetector}$,$ 2~\cite{BPavalanchepaper}$,$ 3~\cite{Ultrasensitive-photodetection}$,$ 4~\cite{Achieving-a-Noise-Limit-with-a-Few-layer-WSe2-Avalanche}$,$ 5~\cite{Bilateral-Geiger-mode-avalanche-in-InSe-Schottky-photodiodes}$,$ 6~\cite{ReSe2avlanche}$,$ 7~\cite{MoS2WSe2HSavalanche}$,$ 8~\cite{RT-lowthresold-wse2_stepwise}$,$ 9~\cite{WSe2_Ws2_heterojunction}$,$ and 10 (commercial Si APD)~\cite{hamamatsu_S3884}; $^{*}$dark data measured at 100 K under reverse bias.}
\label{Figure4}
\end{figure}
Another important parameter for AFETs is the ionization index (\(n\))\cite{ReSe2avlanche,Ultrasensitive-photodetection}, as described in Eq. (2). The value of \(n\) can be extracted from the linear fit of the \(\ln(1-1/M)\) versus \(\ln(|V_{\text{DS}}|)\) plot. Figure 4d shows the variation of \(\ln(1-1/M)\) with \(\ln(|V_{\text{DS}}|)\) for different laser powers (0--957 nW), while the inset presents the corresponding variation of \(n\) as a function of laser power (1.1--957 nW). For the Ni-h case, $n$ is 4.09 in the dark and 7.80 at 957 nW, whereas for the Pt-e case, $n$ varies mostly between 3 and 4.5 (see Figure S17(b) in the Supporting Information). The overall increase in \(n\) for the Ni-h case reflects the steeper rise of $M$ with $|V_{\text{DS}}|$ under illumination. These values are consistent with previously reported ionization indices for other 2D-material-based avalanche photodetectors\cite{An-Atomically-Layered-InSe-Avalanche-Photodetector,Channel-Length-Modulated,Mos2nanoscrollpaper,BPavalanchepaper}. The benchmarking of our device against recently reported 2D and conventional APDs is shown in Figures 4e and 4f. Figure 4e shows that the AFET reported in this work has the highest dark $M_{\text{max}}$ among the room-temperature devices, about $10^{3}$ times the typical gain of a commercial Si APD, even though our $M_{\text{max}}$ is a lower bound set by the compliance limit. Its $G_{\text{max}}$ (${\sim}10^{3}$) is also higher than those of most reported devices. Figure 4f shows that it exhibits well-balanced overall performance, among the best of the reported devices, when operating as a lateral Schottky-barrier-based avalanche photodetector at room temperature with a submicron channel length, with $R_{\text{max}}\sim10^2$ A/W, $G_{\text{max}}\sim10^3$, and $M_{\text{max}}\sim10^5$ (see Sections 22 and 23 in the Supporting Information for detailed benchmarking).\\
In conclusion, we demonstrate stable room-temperature avalanche operation in submicron planar Ni/WSe$_2$/Pt AFETs through a systematic comparative study of contact metals and injected carriers. Our results identify Ni-based hole-initiated avalanche as the most effective metal–carrier combination. The observation of a multiplication factor $M>1$ together with an ionization index $n>1$, with an abrupt, repeatable and non-destructive increase of the current at a gate-independent critical voltage, confirms the presence of impact ionization\cite{Channel-Length-Modulated,ReSe2avlanche}. Moreover, our devices follow a relatively simple fabrication process based on standard lithography and metal deposition, which is compatible with scalable processing and could, in principle, be extended to large-area photodetectors using wafer-scale 2D materials\cite{wse2growth,2Dmaterialsgrowth}. The enhanced performance is attributed to Schottky barrier engineering and carrier injection optimization, which govern carrier transport in the device. Furthermore, the achieved performance metrics place our devices among the best-performing Schottky-junction-based APDs with submicron channel length at room temperature, highlighting the potential of contact-engineered 2D avalanche devices for applications in quantum technologies, astronomical imaging, medical imaging, and LiDAR. Overall, these findings provide new insight into carrier injection physics and offer a pathway toward future high-performance photodetectors.
\section*{Supporting Information}
The Supporting Information contains fabrication and measurement details, supporting electrical and optoelectronic data, and benchmarking tables (PDF).
\section*{Author Information}
\textbf{Corresponding Author:} Saurabh Lodha, Email: slodha@ee.iitb.ac.in. \textbf{Notes:} The authors declare no competing financial interest.
\section*{Author Contributions}
S.M. and S.L. conceived the project and wrote the manuscript. S.M. fabricated the devices, performed the electrical and optoelectronic measurements, and analyzed the data. P.C. assisted with the data analysis and manuscript preparation. S.L. supervised the project and acquired the funding. All authors discussed the results, revised the manuscript and approved its final version.
\section*{Data Availability}
The data that support the findings of this study are available from the corresponding author upon reasonable request.
\section*{Acknowledgment}
The authors acknowledge the Indian Institute of Technology Bombay Nanofabrication Facility (IITBNF) and the 2D Materials and Devices Lab for providing access to facilities for device fabrication and characterization. S.L. acknowledges funding support from the Department of Science and Technology (DST), Government of India, under the project grant DST/NM/TUE/QM-8/2019 (G)/2, and from the National Quantum Mission, an initiative of DST, Government of India.
\newpage
\bibliography{references}

\end{document}


\maketitle
\newpage
\renewcommand{\contentsname}{Table of Contents}
\tableofcontents
\newpage
\subsection{Section 1: Methods} 
\textbf{1. Device Fabrication:}
The devices were fabricated on a single-side-polished 4-inch p$^{++}$ Si wafer with 285-nm SiO$_2$ grown on top (NOVA Electronic Materials, LLC). Hexagonal boron nitride (hBN, SPI Supplies) and tungsten diselenide (WSe$_2$, SPI Supplies) crystals were mechanically exfoliated with 3M Magic Scotch tape. The hBN flake was then transferred from the Scotch tape onto a polydimethylsiloxane (PDMS) stamp. The PDMS stamp was fixed onto a glass slide with double-sided tape and inspected using an Olympus BX-63 optical microscope. The glass slide was then attached to a micromanipulator. The hBN flake was deterministically transferred onto the Si/SiO$_2$ substrate using the micromanipulator under an Olympus BX-63 microscope. During the transfer process, the Si/SiO$_2$ substrate was placed on top of a microheater (HT19R, Thorlabs). After the hBN was aligned and placed on the substrate, the entire structure, consisting of the Si/SiO$_2$ substrate, the hBN flake along with the PDMS stamp, and the glass slide, was heated to \SI{60}{\celsius} to weaken the adhesion between the PDMS stamp and the hBN flake, leaving behind only the hBN flake on the Si/SiO$_2$ substrate after PDMS release. The same transfer process was followed for aligning and placing WSe$_2$ on top of hBN. Next, a bilayer e-beam resist consisting of EL9 and PMMA 950K A4 (4\% in anisole) was spin-coated onto the sample sequentially and baked at \SI{180}{\celsius} for \SI{7}{\minute} (EL9) and \SI{2}{\minute} (PMMA), respectively, to remove residual solvents. The resist was then patterned using a RAITH Voyager electron-beam lithography system and developed in a 1:3 mixture of 4-methyl-2-pentanone (MIBK) and 2-propanol (IPA). Following development, a <5-nm-thick titanium (Ti) adhesion layer, followed by 30 nm nickel (Ni) and 100 nm gold (Au), was deposited using a 7-target AJA ATC sputter system to form the Ni contacts. The lift-off process was performed by immersing the sample in acetone, followed by IPA.
The same fabrication process was repeated using a <5-nm-thick titanium (Ti) adhesion layer, followed by 30 nm platinum (Pt) and 100 nm gold (Au), to form the Pt contacts.
Ti acted only as an adhesion layer for both contacts. The Au top layer ensured robust wire bonding to the custom-designed PCB carriers used in the optoelectronic measurement setup. The WSe$_2$ FETs were then annealed in ambient air at \SI{100}{\celsius} for 1 hour to remove resist residues and improve electrical performance\cite{wang2016does}. A schematic of the fabrication flow is shown in Figure S1. 
\newline
\textbf{2. Device Characterization:}
The device image in Figure 1b was taken using an Olympus BX-63 optical microscope. Raman and photoluminescence (PL) spectroscopy were performed using a Horiba HR800 system with a 532 nm laser. AFM measurements for WSe$_2$ and hBN flakes were carried out on an MFP-3D system by Oxford Instruments.
All electrical measurements were performed under ambient conditions using an Olympus BX-63 microscope and a Keysight B1500A semiconductor device analyzer. Optoelectronic characterization was also carried out under ambient conditions using laser illumination from an NKT SuperK SELECT source operating in the 450--900 nm wavelength range. The laser beam was focused onto the device through the 20$\times$ objective lens of the Olympus BX-63 microscope, with the laser spot radius maintained at ${\sim}$8~$\mu$m. The incident optical power was controlled using appropriate optical density filters from HOLMARC placed in the laser beam path. A detailed schematic of the optoelectronic measurement setup is provided in Figure S2.
\begin{figure}[H]
\centerline{\includegraphics[scale=1]{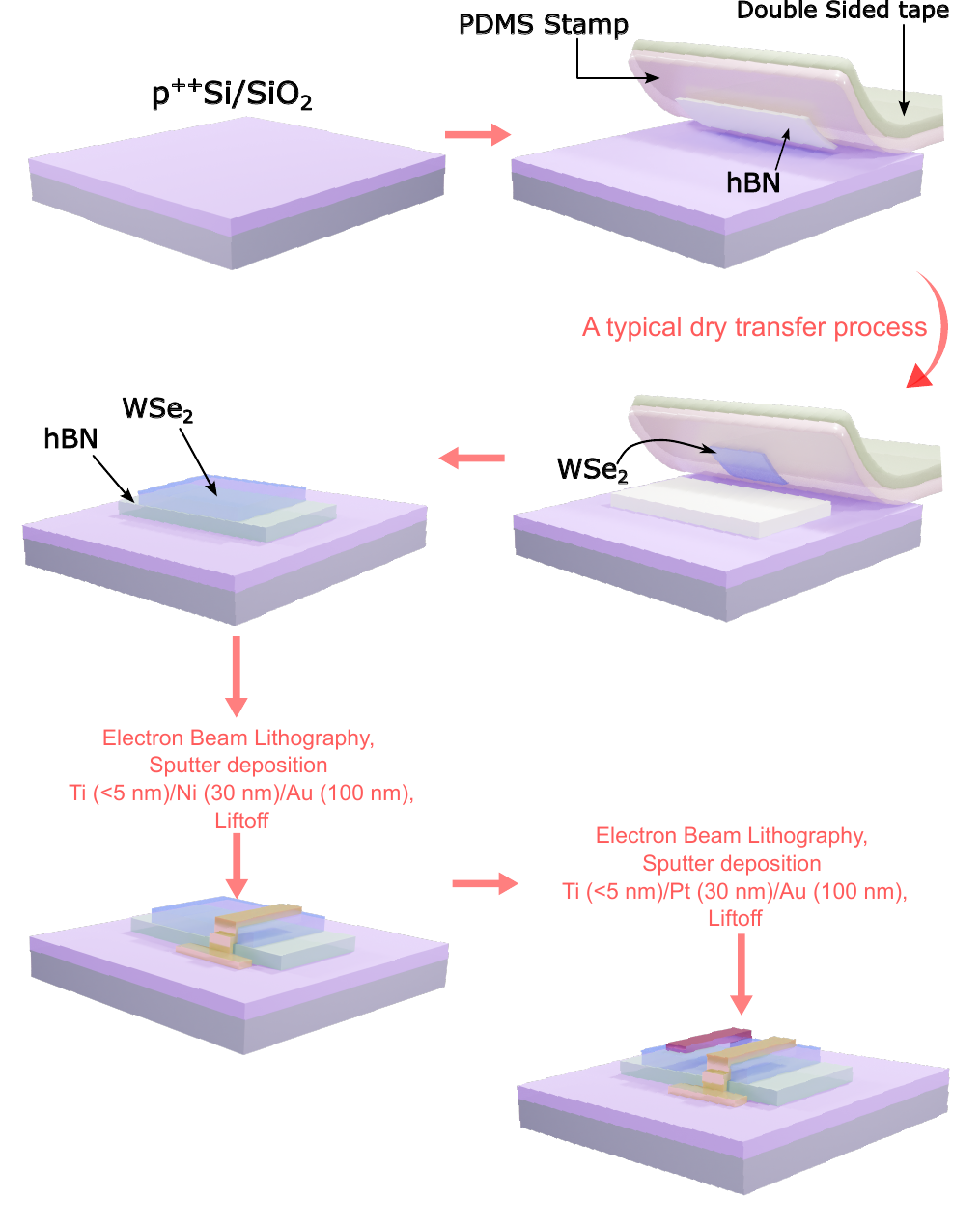}}
\caption*{Figure S1: Device fabrication flow.}
\end{figure}
\newpage
\subsection{Section 2: Optoelectronic measurement scheme for the AFET}
\begin{figure}[H]
\centerline{\includegraphics[scale=1]{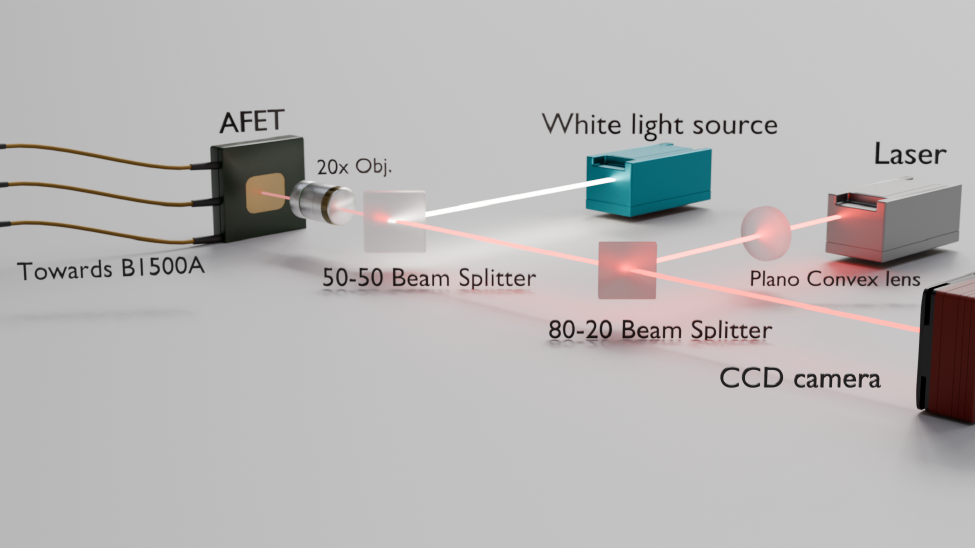}}
\caption*{Figure S2: Graphical representation of the optoelectronic measurement setup.}
\end{figure}
\subsection{Section 3: AFM images} 
\begin{figure}[H]
\centerline{\includegraphics[scale=1.0]{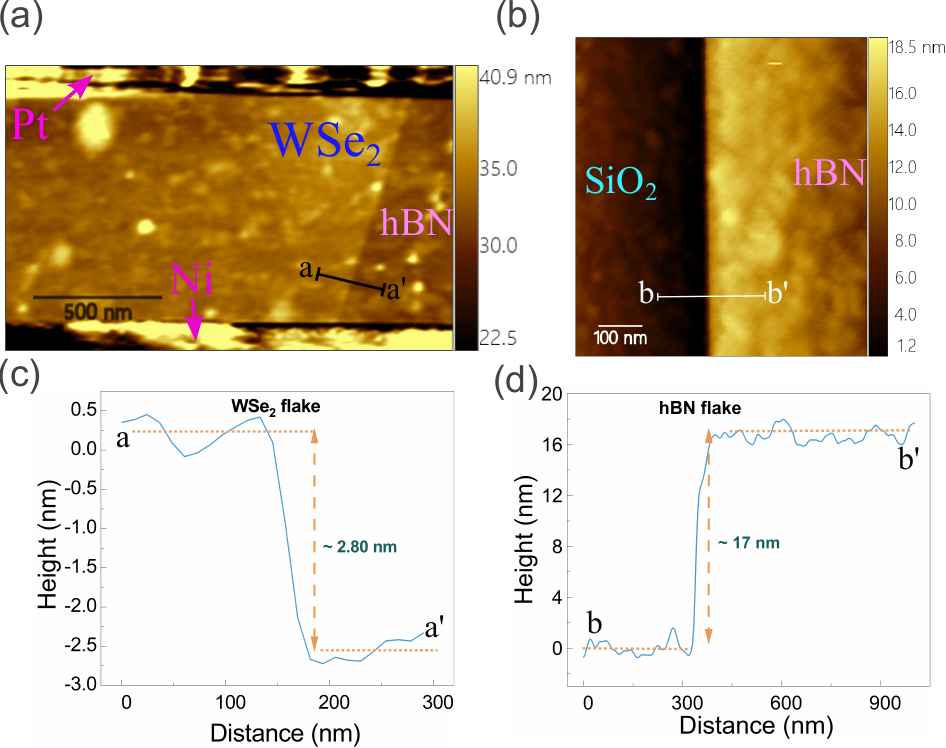}}
\caption*{Figure S3: AFM images of (a) WSe$_2$ and (b) hBN flakes, with the corresponding height profiles in (c) and (d).}
\end{figure}
\subsection{Section 4: Barrier height comparison from output characteristics}
\begin{figure}[H]
    \centerline{\includegraphics[scale=1]{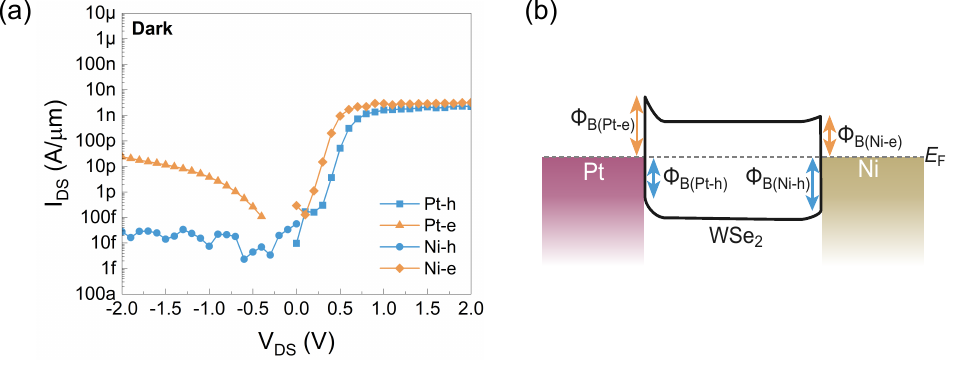}}
    \caption*{Figure S4: (a) Output characteristics for all four combinations under dark conditions ($V_{\text{GS}}=-20$~V for Ni-h and Pt-h; $V_{\text{GS}}=0$~V for Ni-e and Pt-e). (b) Band diagram at equilibrium with no applied bias.}
\end{figure}
A higher Schottky barrier restricts carrier injection, thereby leading to a lower current at the same applied voltage\cite{contactengg_MoS2_Sc_SDas}. This can be seen from Figures S4(a) and (b). Since $\Phi_{\text{B(Pt-e)}}>\Phi_{\text{B(Ni-e)}}$, the current $I_{\text{DS(Pt-e)}}(V_{\text{DS}}=-2\ \text{V})<I_{\text{DS(Ni-e)}}(V_{\text{DS}}=2\ \text{V})$; similarly,
$\Phi_{\text{B(Pt-h)}}<\Phi_{\text{B(Ni-h)}}$ and the current $I_{\text{DS(Pt-h)}}(V_{\text{DS}}=2\ \text{V})>I_{\text{DS(Ni-h)}}(V_{\text{DS}}=-2\ \text{V})$.
These findings clearly show that using asymmetric contact metals produces a significant difference in Schottky barrier heights and thus effectively modulates the channel current.

To quantify these barriers, we extracted effective barrier heights from the same dark output characteristics (Figure S4(a)). Absolute values would require temperature-dependent measurements at the flat-band condition;\cite{contactengg_MoS2_Sc_SDas,allain2015contacts} instead, we use the ratio of currents measured at a single temperature, so that the contact area and the Richardson constant are not needed. The current through each Schottky contact can be written as\cite{varghese2024piezo,anwar1999thermionic}
\begin{equation}
I_{\text{DS}}=I_{\text{S}}\left[1-\exp\left(\frac{qV_{\text{j}}}{\eta k_{\text{B}}T}\right)\right],\qquad I_{\text{S}}=SA^{*}T^{3/2}\exp\left(-\frac{\Phi_{\text{B}}}{\eta k_{\text{B}}T}\right)
\label{eqS_single}
\end{equation}
where $V_{\text{j}}$ is the voltage across the junction, $I_{\text{S}}$ the junction saturation current, $S$ the injecting width, $A^{*}$ the two-dimensional Richardson constant and $\eta$ the ideality factor, which is greater than 1 when thermionic-field emission or barrier inhomogeneity contributes to the current.\cite{padovani1966tfe,werner1991inhomogeneity} In our device, the two contacts act as back-to-back Schottky junctions:\cite{sze1971msm,nouchi2014msm} the contact that injects a carrier is reverse-biased and the one that collects it is forward-biased. In the Pt-h case, for example, holes are injected at Pt and collected at Ni. Since the same current flows through both junctions and, neglecting the channel resistance, their voltages add up to $|V_{\text{DS}}|$, eliminating the individual junction voltages gives\cite{grillo2021doubleschottky}
\begin{equation}
I_{\text{DS(Pt-h)}}=\frac{I_{\text{S(Pt-h)}}I_{\text{S(Ni-h)}}\left(\xi-1\right)}{I_{\text{S(Pt-h)}}+I_{\text{S(Ni-h)}}\,\xi}=\frac{I_{\text{S(Pt-h)}}\left(1-\xi^{-1}\right)}{1+I_{\text{S(Pt-h)}}/\left(I_{\text{S(Ni-h)}}\xi\right)},\qquad \xi=\exp\left(\frac{q|V_{\text{DS}}|}{\eta k_{\text{B}}T}\right)
\label{eqS_series}
\end{equation}
and the other three cases follow by exchanging the metals (Ni-h) or the carrier type (Pt-e and Ni-e). For Pt-h and Ni-e, where the injecting contact has the lower barrier, the current rises exponentially before it saturates, and least-squares fits of $\ln I_{\text{DS}}$ to Equation (\ref{eqS_series}) and its Ni-e counterpart give the ideality factors for holes ($\eta_{\text{h}}$, from Pt-h) and for electrons ($\eta_{\text{e}}$, from Ni-e), together with the junction saturation currents of both contacts.\\ 
With these fitted values, $\xi^{-1}<10^{-20}$ and the second term in the denominator, $I_{\text{S(Pt-h)}}/(I_{\text{S(Ni-h)}}\xi)$ for Pt-h, is below $2\times10^{-14}$ at $|V_{\text{DS}}|=2$~V for all four cases. Both terms are therefore negligible, so the measured current of each case at $|V_{\text{DS}}|=2$~V in Figure S4(a) equals the junction saturation current of its injecting contact, e.g.\ $I_{\text{S(Pt-h)}}=I_{\text{DS(Pt-h)}}(V_{\text{DS}}=2~\text{V})$ and $I_{\text{S(Ni-h)}}=I_{\text{DS(Ni-h)}}(V_{\text{DS}}=-2~\text{V})$.

Taking the ratio of the hole and electron junction saturation currents at the same contact M (Pt or Ni) cancels $S$ and $T^{3/2}$, and also $A^{*}$ if it is taken to be the same for both carriers. Replacing each saturation current by the corresponding measured current at $|V_{\text{DS}}|=2$~V,
\begin{equation}
X_{\text{M}}\equiv\ln\frac{I_{\text{S(M-h)}}}{I_{\text{S(M-e)}}}=\left.\ln\frac{|I_{\text{DS(M-h)}}|}{|I_{\text{DS(M-e)}}|}\right|_{|V_{\text{DS}}|=2~\text{V}}=\frac{\Phi_{\text{B(M-e)}}}{\eta_{\text{e}}k_{\text{B}}T}-\frac{\Phi_{\text{B(M-h)}}}{\eta_{\text{h}}k_{\text{B}}T}
\label{eqS_ratio}
\end{equation}
Because both barriers are measured from the same interface Fermi level, $\Phi_{\text{B(M-e)}}+\Phi_{\text{B(M-h)}}=E_g$.\cite{Szebook} Substituting this into Equation (\ref{eqS_ratio}) gives
\begin{equation}
\Phi_{\text{B(M-e)}}=\frac{\eta_{\text{e}}\left(\eta_{\text{h}}k_{\text{B}}T\,X_{\text{M}}+E_g\right)}{\eta_{\text{e}}+\eta_{\text{h}}},\qquad \Phi_{\text{B(M-h)}}=E_g-\Phi_{\text{B(M-e)}}
\label{eqS_solution}
\end{equation}

The fits give $\eta_{\text{h}}=1.65$ (Pt-h, 0.3--1.5~V) and $\eta_{\text{e}}=1.62$ (Ni-e, 0.1--1.5~V). With $k_{\text{B}}T=0.026$~eV, $E_g=1.24$~eV,\cite{abin_wse2_res2} $X_{\text{Pt}}=\ln(1.05\times10^{-8}/1.13\times10^{-10})=4.53$ and $X_{\text{Ni}}=\ln(1.31\times10^{-13}/1.50\times10^{-8})=-11.65$ (total currents in A, obtained from the A/$\mu$m values of Figure S4(a) with $W_{\text{ch}}=4.73~\mu$m), Equation (\ref{eqS_solution}) gives the barrier heights listed in Table S1. If $\eta$ is set to 1 in the barrier term, as done by Varghese \textit{et al.},\cite{varghese2024piezo} the barriers become 0.68/0.56~eV (Pt-e/Pt-h) and 0.47/0.77~eV (Ni-e/Ni-h), with the same ordering.

As Table S1 shows, a higher injecting barrier gives a lower junction saturation current, and hence a higher $M_{\text{max}}$.\cite{contactenggfor2Dmaterials-SDas} In this device, $|V_{\text{cr}}|$ follows the order of the barrier height, and $M_{\text{max}}$ broadly follows it, as discussed in the main text. Note that $|V_{\text{cr}}|$ is not used to determine or verify the barrier heights, which are extracted from the dark output characteristics;\cite{varghese2024piezo} $|V_{\text{cr}}|$ is obtained independently (Section 10)\cite{Channel-Length-Modulated,Miller.PhysRev.105.1246} and also depends on device-specific factors such as channel length and thickness\cite{Channel-Length-Modulated,Achieving-a-Noise-Limit-with-a-Few-layer-WSe2-Avalanche}.

\begin{table}[H]
\caption*{Table S1: Effective Schottky barrier height of the injecting contact and dark maximum multiplication factor for the four cases of the main device.}
\centering
\renewcommand{\arraystretch}{1.3}
\setlength{\tabcolsep}{8pt}
\begin{tabular}{cccc}
\toprule
\textbf{Case} & Injecting barrier & $\Phi_{\text{B}}$ (eV) & $M_{\text{max}}$ \\
\midrule
Ni-h & $\Phi_{\text{B(Ni-h)}}$ & 0.87 & $1.16\times10^{5}$ \\
Pt-e & $\Phi_{\text{B(Pt-e)}}$ & 0.71 & $7.32\times10^{3}$ \\
Pt-h & $\Phi_{\text{B(Pt-h)}}$ & 0.53 & $1.33\times10^{2}$ \\
Ni-e & $\Phi_{\text{B(Ni-e)}}$ & 0.37 & $1.36\times10^{2}$ \\
\bottomrule
\end{tabular}
\end{table}
\footnotesize
Note: 
\begin{itemize}
    \item These barrier heights are approximate estimates: they rely on single-temperature measurements, an assumed band gap and near-floor currents, and should therefore be regarded as indicative rather than quantitative.
    \item Here, $E_g=1.24$~eV is the indirect band gap calculated for four-layer WSe$_2$,\cite{abin_wse2_res2} consistent with the thickness of our flake (3--4 layers), whereas the PL peak at 822~nm (1.51~eV, Figure 1d(ii)) corresponds to the phonon-assisted optical transition. Using 1.51~eV instead raises each barrier height by $\approx$0.13~eV and increases $\lambda_{\text{e,h}}$ by $\approx$22\%. In addition, the currents at $|V_{\text{DS}}|=2$~V are not fully saturated owing to drain-induced barrier thinning (Section 7), and the electron and hole currents are measured at different gate voltages, so that gate-induced band bending does not fully cancel in $X_{\text{M}}$. None of these effects changes the ordering of the four cases or any of the conclusions.
\end{itemize}
\normalsize

\subsection{Section 5: Comparison of Ni/WSe$_2$/Ni device with Ni/WSe$_2$/Pt device}
Figure S5 gives an approximate comparison of two similar devices on the same WSe$_2$ flake: a Ni/WSe$_2$/Ni device (with $L_{\text{ch}}=0.72~\mu\text{m}$ and $W_{\text{ch}}=4.30~\mu\text{m}$) and a Ni/WSe$_2$/Pt device (with $L_{\text{ch}}=1.77~\mu\text{m}$ and $W_{\text{ch}}=4.30~\mu\text{m}$). The output characteristics indicate that the asymmetric Ni-Pt device shows a lower current than the Ni-Ni device. Since the two devices have different channel lengths, this comparison is only qualitative.
\begin{figure}[H]
    \centerline{\includegraphics[scale=0.6]{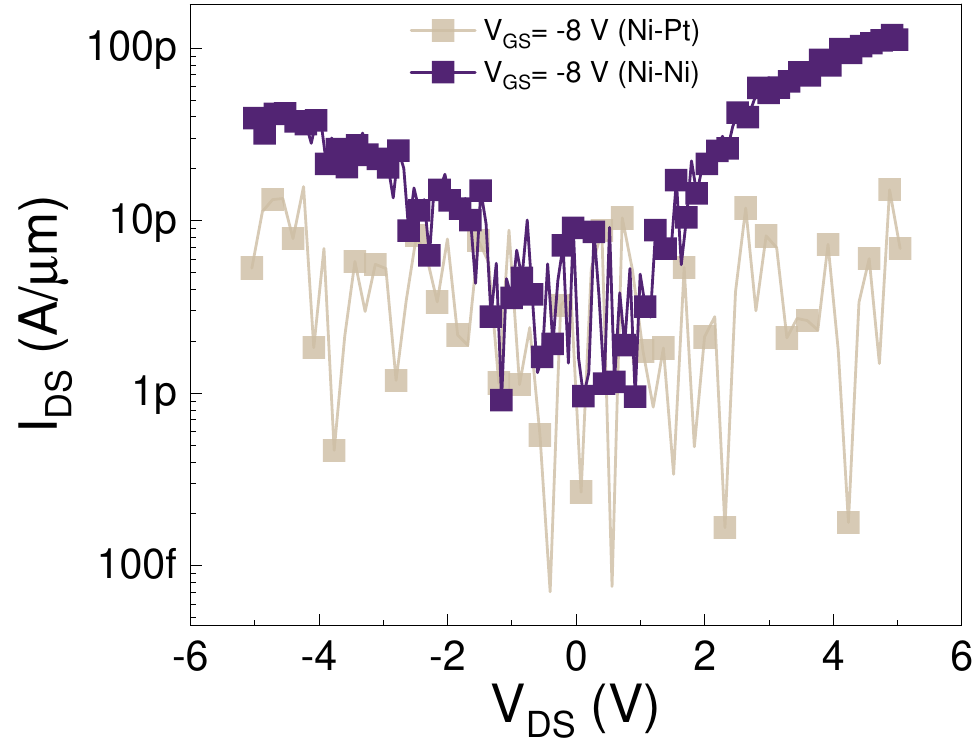}}
    \caption*{Figure S5: Output $I_{\text{DS}}-V_{\text{DS}}$ characteristics of a Ni/WSe$_2$/Ni device (with $L_{\text{ch}}=0.72~\mu\text{m}$) and a Ni/WSe$_2$/Pt device (with $L_{\text{ch}}=1.77~\mu\text{m}$).}
\end{figure}

\subsection{Section 6: Transfer characteristics of the AFET}
\begin{figure}[H]
    \centerline{\includegraphics[scale=0.5]{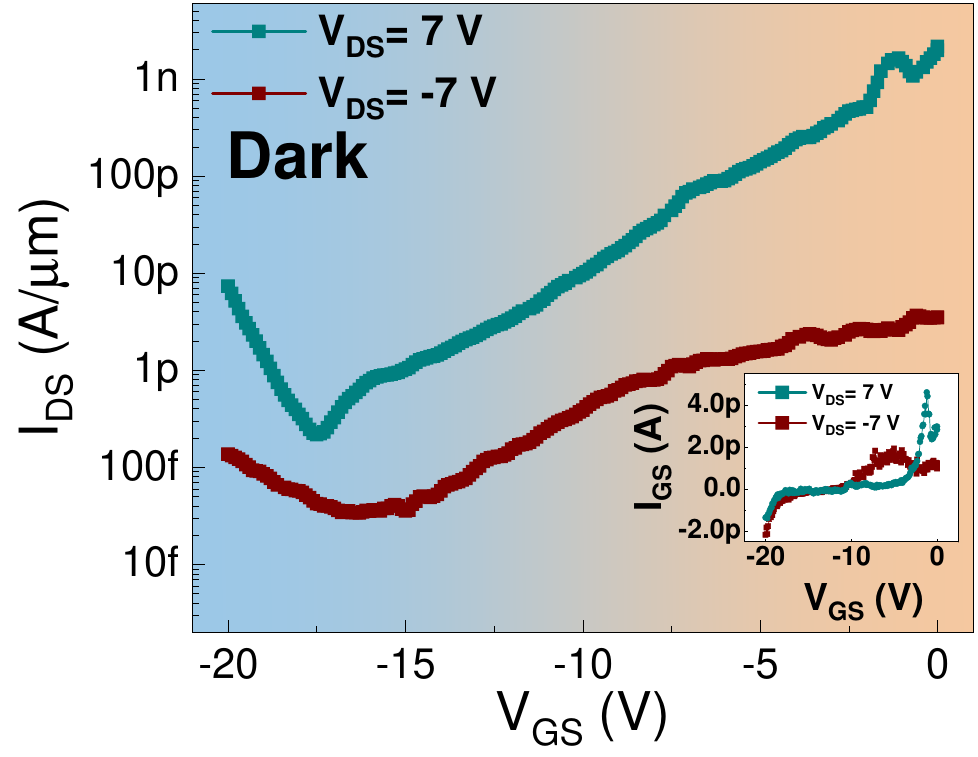}}
    \caption*{Figure S6: Transfer characteristics of the AFET under dark conditions for $V_{\text{DS}}=\pm7$ V. The inset shows the gate leakage current.}
\end{figure}
\subsection{Section 7: Avalanche breakdown mechanism in 2D AFETs} 
As discussed in the main text, the difference between the work function of the metal and the electron affinity of the semiconductor leads to the formation of a Schottky barrier at the metal–semiconductor interface\cite{Szebook}. As the drain bias increases, the field-effect transistor (FET) transitions from the linear to the saturation regime; Figure S7(a) illustrates the corresponding energy band diagram for the Ni-h configuration. With a further increase in drain bias, the Schottky barrier progressively narrows. This drain-induced barrier thinning enhances the tunneling current, thereby increasing the overall channel current for a fixed gate bias\cite{Ultrasensitive-photodetection}. The underlying mechanism is further detailed in Figure S7(b), which shows the onset of impact ionization in the channel, ultimately leading to avalanche gain in the AFET. We attribute the abrupt increase in drain current to avalanche carrier multiplication, having excluded other potential mechanisms\cite{Ultrasensitive-photodetection}. Drain-induced barrier lowering (DIBL) is negligible owing to the excellent electrostatics of the 2D geometry and our channel length\cite{ThicknessDependentAvalanche-Tlee,HowGoodMonolayerMoS2Transistorbe}. Thermal breakdown is also unlikely, since the power dissipated at the compliance limit is only $\approx$60~$\mu$W ($1.5~\mu$A $\times$ 41~V). Moreover, the high in-plane thermal conductivity of hBN (${\sim}$420 W m$^{-1}$ K$^{-1}$)\cite{thermalpropertiesofhBN} spreads the heat laterally away from the high-field channel region, and the breakdown is reproduced in consecutive sweeps without degradation (Section 12). Additionally, junction punch-through is incompatible with our atomically thin, undoped device geometry\cite{pierret1996semiconductor}, leaving avalanche multiplication as the most reasonable origin for the observed breakdown. 
\begin{figure}[H]
\centerline{\includegraphics[scale=1]{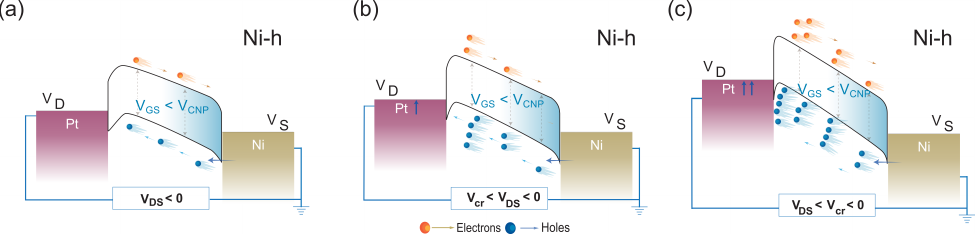}}
\caption*{Figure S7: Band diagrams at different drain biases for a specific gate bias for the Ni-h configuration: (a) before the onset of impact ionization, (b) at the onset of impact ionization, and (c) when the drain voltage exceeds the critical voltage.}
\end{figure}
Once the drain voltage exceeds a critical threshold, the device current increases sharply; this state is depicted by the band diagram in Figure S7(c). This specific operating regime is referred to as Geiger mode, whereas the states illustrated in Figures S7(a) and S7(b) correspond to linear-mode operation. Geiger mode is predominantly utilized in single-photon detection systems, where the single-photon avalanche diode (SPAD) must be integrated with a quenching circuit to protect the device from thermal breakdown. It is important to highlight that the fabricated devices were operated exclusively in the linear mode; Geiger-mode operation could, in principle, be achieved with proper electronics and a suitable measurement setup, which is beyond the scope of this study.
\subsection{Section 8: Gate leakage current for different carrier injection conditions}
\begin{figure}[H]
    \centerline{\includegraphics[scale=0.5]{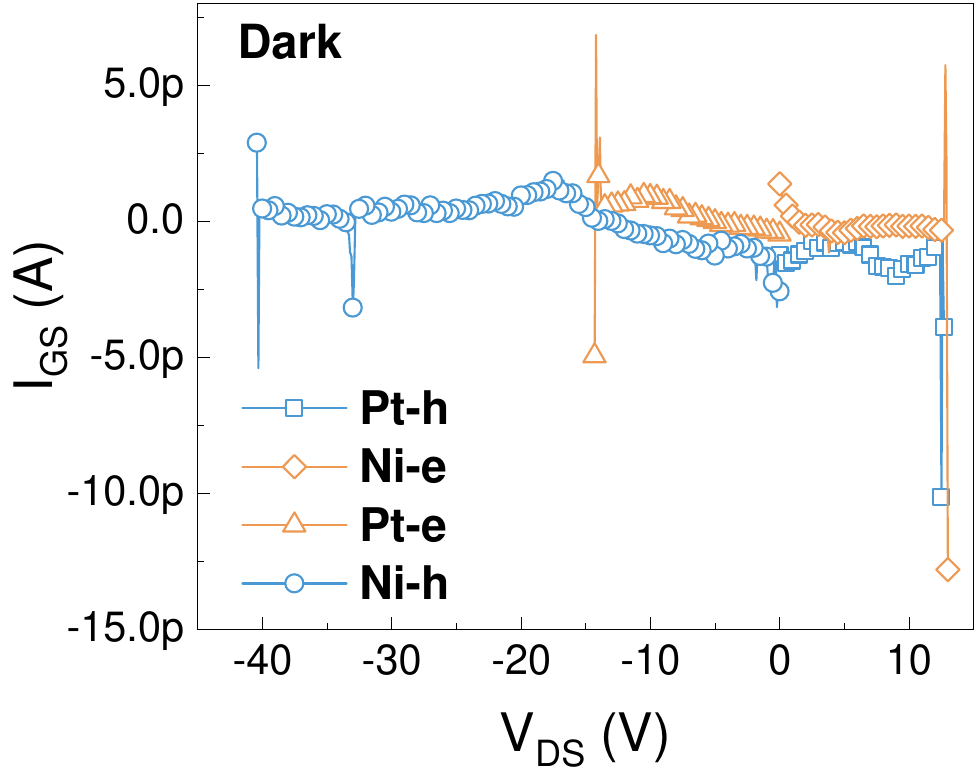}}
    \caption*{Figure S8: Gate leakage current for different carrier injection conditions in the dark.}
\end{figure}
As shown in Figure S8, the gate current remains in the fA--pA range during AFET operation, confirming that the increase in drain current ($I_{\text{DS}}$) originates from avalanche multiplication in the channel rather than from gate leakage.

\subsection{Section 9: Figures of merit below the compliance limit}
To confirm that the multiplication is not set by the 1.5~$\mu$A compliance, $M$, $G$ and $R$ of the Ni-h case were extracted at a fixed fraction of $|V_{\text{cr}}|$ for each $P_{\text{laser}}$ and compared with $M_{\text{max}}$, $G_{\text{max}}$ and $R_{\text{max}}$ (Figure~S9). For the dark case and for $P_{\text{laser}}\leq13.1$~nW, the values were taken at $0.9|V_{\text{cr}}|$, where the current is only 1--30\% of the compliance. Even at this bias, $M$ and $G$ reach $1.3$--$2.7\times10^{3}$ and $R$ reaches 32--74~A/W, showing that the high multiplication is an intrinsic property of the detector. At 86.6 and 957~nW, the current reaches the compliance before $0.9|V_{\text{cr}}|$; therefore, the values were taken at the last point before the compliance ($0.67|V_{\text{cr}}|$ and $0.85|V_{\text{cr}}|$, respectively). At these powers, the values are close to $M_{\text{max}}$, $G_{\text{max}}$ and $R_{\text{max}}$, which confirms that the maxima at high $P_{\text{laser}}$ are set by the compliance and are lower bounds.
\begin{figure}[H]
    \centerline{\includegraphics[scale=0.95]{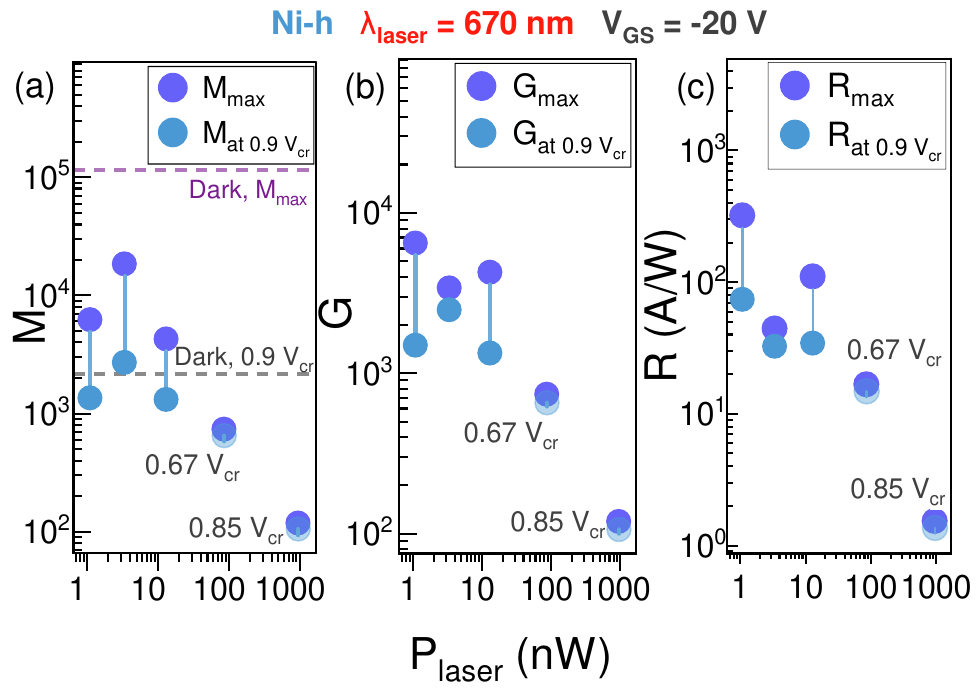}}
    \caption*{Figure S9: (a) $M$, (b) $G$ and (c) $R$ of the Ni-h case as a function of $P_{\text{laser}}$ ($\lambda_{\text{laser}}=670$~nm, $V_{\text{GS}}=-20$~V). Violet circles: $M_{\text{max}}$, $G_{\text{max}}$ and $R_{\text{max}}$; blue circles: values at $0.9|V_{\text{cr}}|$; light blue circles: values at the last point before the 1.5~$\mu$A compliance ($0.67|V_{\text{cr}}|$ and $0.85|V_{\text{cr}}|$ at 86.6 and 957~nW). The vertical lines connect the two values at each $P_{\text{laser}}$. The dashed lines in (a) mark $M$ of the dark current at $0.9|V_{\text{cr}}|$ (grey) and its $M_{\text{max}}$ (violet).}
\end{figure}

\subsection{Section 10: Critical voltage ($V_{\text{cr}}$) extraction} 
During an avalanche event, the multiplication factor ($M$) can be related to the applied voltage as follows\cite{Miller.PhysRev.105.1246,Lee.PhysRev.134.A761}:\begin{equation}M(V_{\text{DS}}) = \frac{1}{1-\left( \frac{V_{\text{DS}}}{V_{\text{cr}}} \right)^{n}}\label{eqS_M_Vcr}\end{equation}where $n$ is the ionization index derived from experimental data, and $V_{\text{cr}}$ is the critical (or breakdown) voltage at which $M \to \infty$. To prevent thermal breakdown of the device, we apply a current compliance (of 1.5 $\mu$A) during measurements. Consequently, $V_{\text{cr}}$ cannot be physically reached during an $I_{\text{DS}}-V_{\text{DS}}$ sweep. Therefore, we estimate $V_{\text{cr}}$ using linear extrapolation. Rearranging Eq.~(\ref{eqS_M_Vcr}) yields:\begin{equation}\ln\left(1-\frac{1}{M}\right)=n \ln(V_{\text{DS}})-n\ln(V_{\text{cr}})\end{equation}Thus, $V_{\text{cr}}$ is defined as the corresponding $V_{\text{DS}}$ at which $M \to \infty$ (i.e., $\ln\left(1-\frac{1}{M}\right) \to 0$; Figure S10(b))\cite{Channel-Length-Modulated}. Here, $I_{\text{DS,sat}}$ was taken as the mean dark current before the onset of multiplication, over $-15\leq V_{\text{DS}}\leq-10$~V (Ni-h), $-2.5\leq V_{\text{DS}}\leq-2.0$~V (Pt-e) and $2\leq V_{\text{DS}}\leq4$~V (Pt-h and Ni-e). The extracted $V_{\text{cr}}$ and $M_{\text{max}}$ are robust to this choice (Section 24). 

Alternatively, $V_{\text{cr}}$ can be calculated using the slope of the $I_{\text{DS}}-V_{\text{DS}}$ plots, where $V_{\text{cr}}$ is taken as the $V_{\text{DS}}$ at which $dI_{\text{DS}}/dV_{\text{DS}}$ shows the onset of abrupt fluctuations (Figure S10a). This method is widely used in the avalanche literature to determine the critical voltage for avalanche photodetectors (APDs)\cite{mckay1953electron,ReSe2avlanche}. In this work, the extrapolation method was used to extract $V_{\text{cr}}$ unless stated otherwise.\\
The primary limitation of the differentiation method is its sensitivity to noise, which requires clean data to avoid false positives. We extracted $V_{\text{cr}}$ using both methodologies and compared the results in Figure S10c. As shown, the extracted voltages show good agreement between the two methods at low laser powers and follow the same overall trend.
\begin{figure}[H]
\centerline{\includegraphics[scale=1]{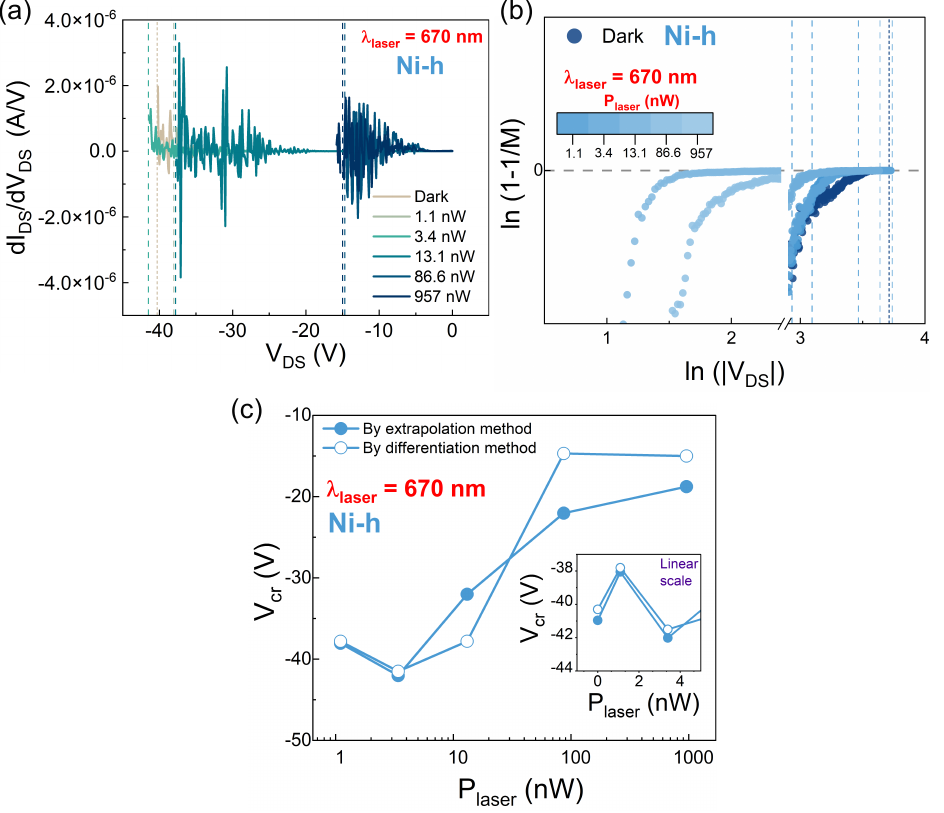}}
\caption*{Figure S10: $V_\text{cr}$ extraction for the Ni-h configuration under 670~nm illumination. (a) $dI_\text{DS}/dV_\text{DS}$ versus $V_\text{DS}$ in the dark and at increasing laser power; dashed lines mark $V_\text{cr}$ from the differentiation method. (b) $\ln(1-1/M)$ versus $\ln|V_\text{DS}|$; dashed lines mark $\ln|V_\text{cr}|$ from the extrapolation method. (c) Comparison of $V_\text{cr}$ as a function of laser power for the two methods. The inset shows the dark and low-power points with the x-axis on a linear scale.}
\end{figure}

\subsection{Section 11: Dependence of critical voltage ($V_{\text{cr}}$) on gate bias ($V_{\text{GS}}$)} 
To examine the gate dependence of the critical voltage ($V_{\text{cr}}$), we measured a similar device ($L_{\text{ch}} \approx 0.73\ \mu\text{m}$, $W_{\text{ch}} \approx 4.6\ \mu\text{m}$). Figure S11(a–d) presents the dark $I_{\text{DS}}-V_{\text{DS}}$ characteristics demonstrating avalanche multiplication for the Pt-e, Ni-e, Ni-h, and Pt-h configurations. The critical voltage values were extracted via the extrapolation method and are summarized in Figure S11(e) to illustrate their variation with gate bias. Figure S11(f) shows the transfer characteristic of this device. The $V_{\text{GS}}$ values used for hole injection ($-6$ to $-14$ V) and electron injection (6 to 14 V) lie on either side of its low-current region ($V_{\text{GS}} \approx -4$ to 4 V), on the hole and electron branches, respectively. As Figure S11(e) clearly shows, $V_{\text{cr}}$ remains largely independent of the applied gate voltage. This weak dependence is expected because avalanche breakdown is primarily driven by the longitudinal electric field generated by the drain bias, rather than by changes in carrier concentration resulting from Schottky barrier modulation by the gate\cite{Channel-Length-Modulated}. The critical voltage is therefore relatively insensitive to the gate bias. This behavior contrasts sharply with the OFF-state operation of the MoS$_2$ avalanche phototransistors in ref.~\citenum{Ultrasensitive-photodetection}, where driving the gate voltage deeper into depletion (e.g., $V_{\text{GS}} \ll V_{\text{th}}$ for n-type conduction) would severely deplete the channel carriers. Under those conditions, a proportionally larger drain voltage magnitude ($|V_{\text{cr}}|$) would be required to sufficiently thin the contact barrier, inject carriers, and trigger the avalanche process\cite{Ultrasensitive-photodetection}.
Avalanche multiplication is reproduced in all four configurations, and $M_{\text{max}}$ follows the same order as in the main device (Ni-h $>$ Pt-e $>$ Pt-h $\gtrsim$ Ni-e; Figure S11(g)), whereas the order of $|V_{\text{cr}}|$ differs from that of the main device, indicating that $V_{\text{cr}}$ also depends on device-specific factors such as the fabrication conditions, channel length and channel thickness\cite{Channel-Length-Modulated,Achieving-a-Noise-Limit-with-a-Few-layer-WSe2-Avalanche}. 
Figure S11(h) shows the dark ionization coefficients of this device for the Ni-h and Pt-e configurations at $|V_{\text{GS}}| = 14$ V, extracted with the same procedure as for the main device (Section 17). The Shockley fits give $\alpha_{\text{h}}^{\infty} = 1.94\times10^{6}$ cm$^{-1}$ and $\beta_{\text{h}} = 7.88\times10^{5}$ V/cm for holes (Ni-h), and $\alpha_{\text{e}}^{\infty} = 1.41\times10^{5}$ cm$^{-1}$ and $\beta_{\text{e}} = 4.77\times10^{5}$ V/cm for electrons (Pt-e). Taking the band gap of the main device (Section 20), these correspond to $\lambda_{\text{h}} \approx 23$ nm and $\lambda_{\text{e}} \approx 40$ nm. These effective parameters are influenced by device-specific factors, such as the channel length, the flake thickness (and hence the band gap), the contact interface and the fitting range. Nevertheless, the trend $\lambda_{\text{e}} > \lambda_{\text{h}}$ observed in the main device is reproduced.
\begin{figure}[H]
\centerline{\includegraphics[scale=1]{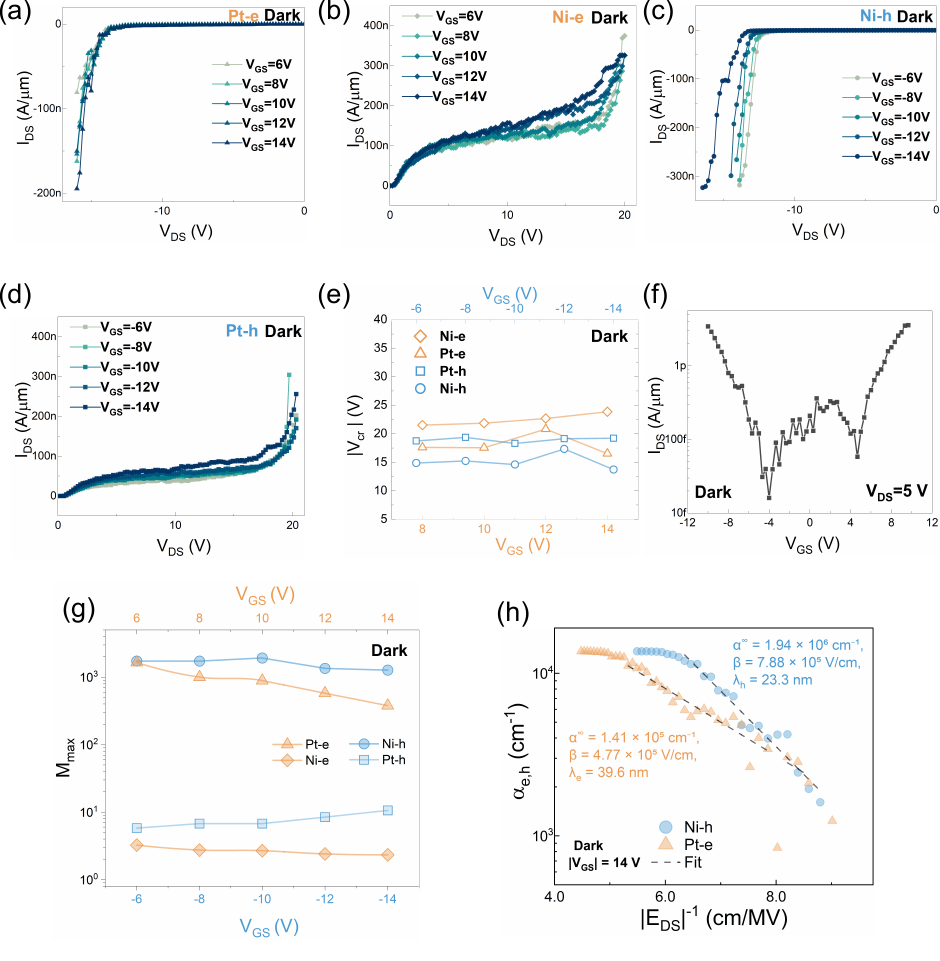}}
\caption*{Figure S11: Dark $I_{\text{DS}}-V_{\text{DS}}$ characteristics demonstrating avalanche multiplication for the (a) Pt-e, (b) Ni-e, (c) Ni-h, and (d) Pt-h configurations. (e) Variation of the extracted critical voltage ($|V_{\text{cr}}|$) as a function of gate voltage for all four cases. (f) Transfer characteristic of the same device at $V_{\text{DS}} = 5$ V under dark conditions. (g) Maximum multiplication factor ($M_{\text{max}}$) as a function of gate voltage for all four cases. (h) Ionization coefficients ($\alpha_{\text{e,h}}$) under dark conditions as a function of the inverse of the electric field ($|E_{\text{DS}}|^{-1}$) for the Ni-h and Pt-e configurations of the same device ($|V_{\text{GS}}| = 14$ V); dashed lines are Shockley fits.}
\end{figure}
\subsection{Section 12: Repeatability of the measurements}
To verify that the avalanche process is repeatable and non-destructive, consecutive dark $I_{\text{DS}}-V_{\text{DS}}$ sweeps were recorded on the second device ($L_{\text{ch}} \approx 0.73\ \mu\text{m}$, $W_{\text{ch}} \approx 4.6\ \mu\text{m}$; Section 11). Figure S12 shows its first consecutive sweeps for the Ni-h configuration at $V_{\text{GS}} = -8$ V, recorded before the measurements of Section 11. In every sweep, the current rises abruptly until it is limited by the compliance, and the next sweep again shows the abrupt breakdown, demonstrating that the avalanche breakdown is repeatable and does not damage the device. The gate leakage current remains in the pA range throughout the sweeps (inset of Figure S12), far below $I_{\text{DS}}$.
\begin{figure}[H]
\centerline{\includegraphics[scale=0.6]{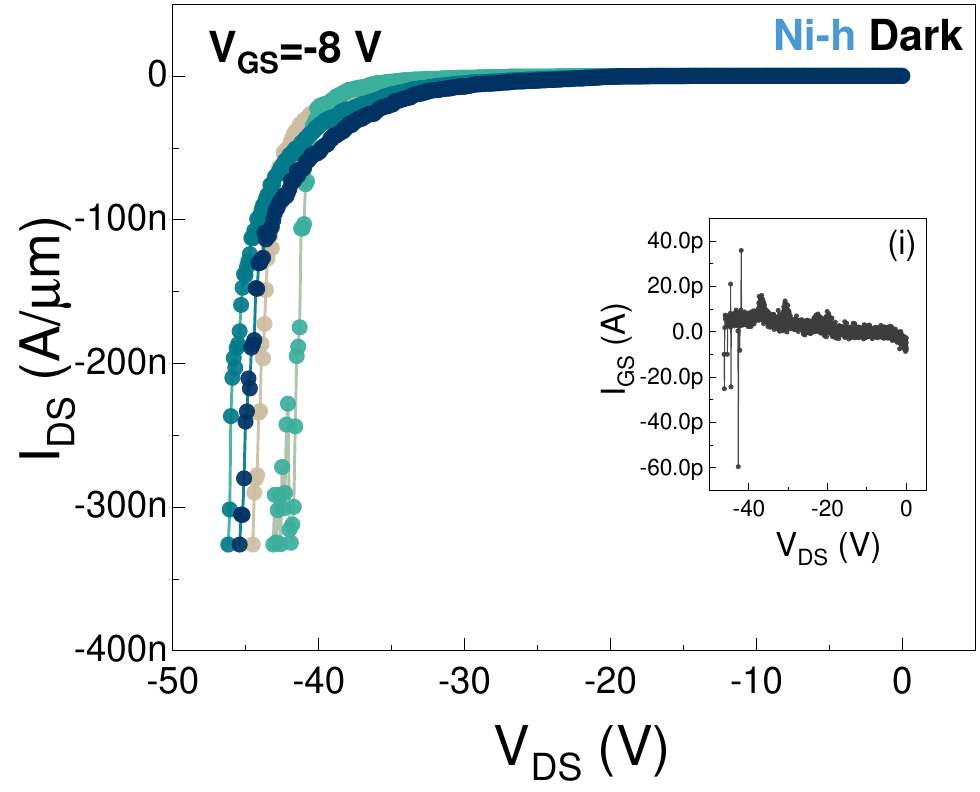}}
\caption*{Figure S12: First consecutive $I_{\text{DS}}-V_{\text{DS}}$ sweeps of the second device for the Ni-h configuration at $V_{\text{GS}} = -8$ V under dark conditions, recorded before the measurements in Section 11.}
\end{figure}
\newpage
\subsection{Section 13: Spectral response of the AFET}
\begin{figure}[H]
    \centerline{\includegraphics[scale=0.5]{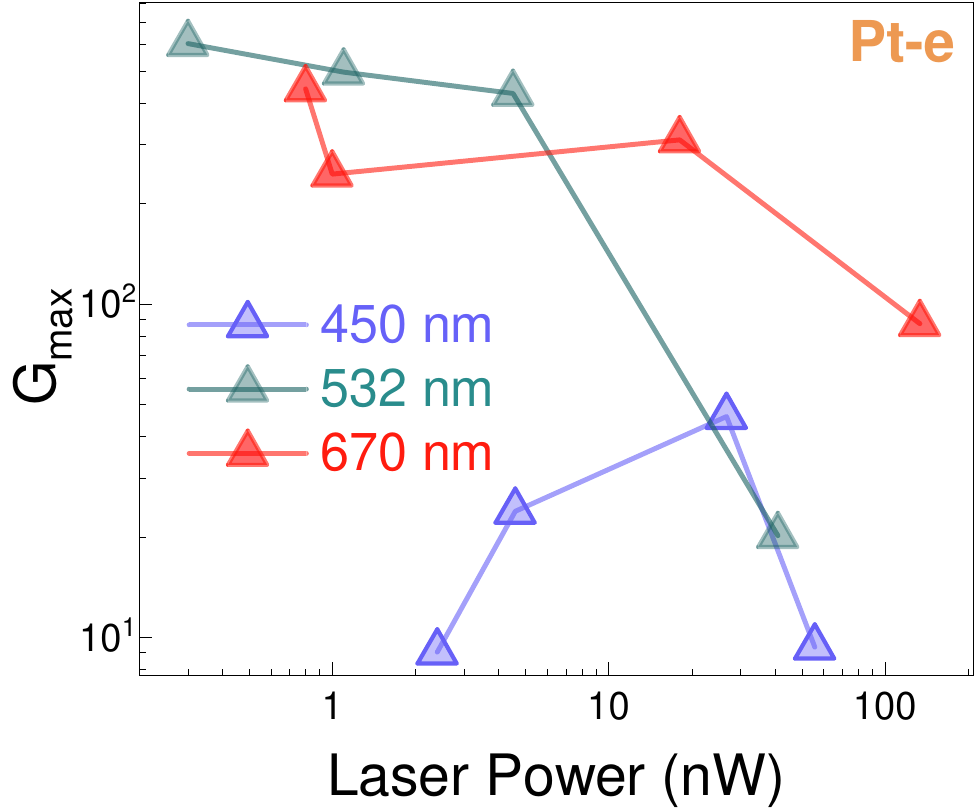}}
    \caption*{Figure S13: Maximum photogain ($G_{\text{max}}$) of a similar Ni/WSe$_2$/Pt AFET with $L_{\text{ch}} \approx 0.76\ \mu\text{m}$ as a function of laser power at three different wavelengths for the Pt-e case.}
\end{figure}
Figure S13 shows that $G_{\text{max}}$ is more consistent when the illumination is at 670 nm than when it is at 532 nm or 450 nm for the relevant optical powers. At low powers ($\lesssim5$~nW), $G_{\text{max}}$ at 532 nm is comparable to that at 670 nm, but at higher powers, and at all powers for 450 nm, $G_{\text{max}}$ decreases as the photon energy increases (i.e., as the wavelength decreases from 670 to 450 nm). This may be related to the larger excess energy that hot carriers lose to phonon scattering during thermalization at higher photon energies (shorter wavelengths), which reduces the efficiency of impact ionization. The decrease in $G_{\text{max}}$ with increasing laser power can be attributed to the filling of deep interface traps; it is least pronounced at 670 nm (about fivefold up to 134 nW, compared with more than an order of magnitude at 532 nm), and in this device it is smaller than in the main device, reflecting device-to-device variation. As a result, we used 670 nm laser illumination for our optoelectronic measurements.

\subsection{Section 14: Optoelectronic data for other injection configurations}
\begin{figure}[H]
\centerline{\includegraphics[scale=1]{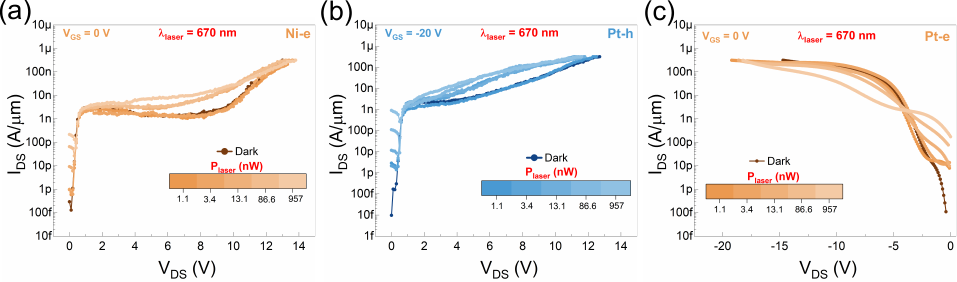}}
\caption*{Figure S14: Output characteristics of the AFET as a function of laser power at a wavelength of 670 nm for the (a) Ni-e, (b) Pt-h, and (c) Pt-e cases.}
\end{figure}
Figure S14 shows the output current-voltage plots under 670 nm light illumination for different biasing conditions of the AFET. As expected, the saturation current is much higher in the Ni-e and Pt-h cases, as can be seen in Figures S14(a) and (b). As shown in Figure S14(c), the photo-induced drain current is higher than the dark current before the onset of multiplication but drops below it at the onset of the avalanche regime due to carrier trapping. Specifically, in the Pt-e configuration, increasing laser power yields increasingly negative photocurrents beyond saturation. This is attributed to deep electron traps near the Pt contact interface. When illuminated by an intense laser, these traps capture photogenerated carriers, reducing the overall current. While weak before the onset of multiplication ($|V_{\text{DS}}|\lesssim 2.5~$V for Pt-e), this trapping mechanism is amplified once impact ionization begins. Consequently, trap-assisted processes dominate and suppress the photo-induced current in the avalanche region. Consistently, the extracted $\alpha_{\text{e}}^{\infty}$ of the Pt-e case decreases monotonically by about an order of magnitude with increasing laser power (Figure S20).

\subsection{Section 15: Responsivity (R) and detectivity (D$^*$) for the Ni-h case}
\begin{figure}[H]
    \centerline{\includegraphics[scale=1]{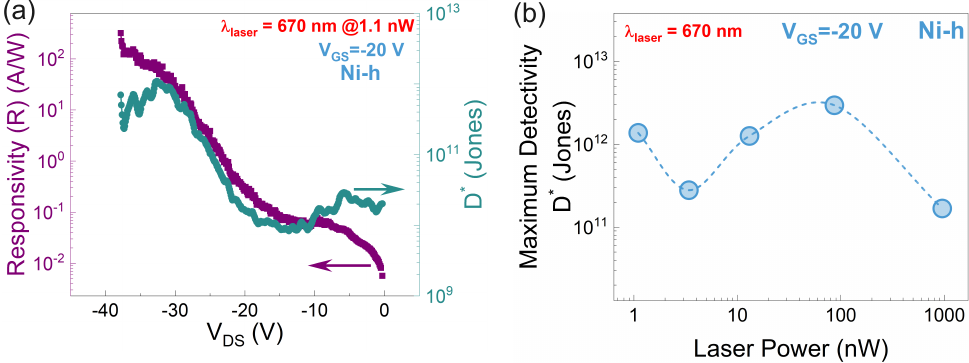}}
    \caption*{Figure S15: (a) The responsivity (left) and detectivity (right) as a function of drain-source voltage ($V_{\text{DS}}$) for the Ni-h case with 670 nm laser excitation at 1.1 nW optical power. (b) Maximum detectivity as a function of the incident laser power for the Ni-h configuration, with 670 nm laser excitation.}
\end{figure}
The shot-noise-limited detectivity (D$^*$) of a photodetector can be expressed as: 
\begin{equation}
    D^{*}=\frac{R\sqrt{AB}}{i_{\text{n}}} \label{eqS_Dstar}
\end{equation}
\begin{equation}
    i_{\text{n}}=\sqrt{2qI_{\text{dark}}B} \label{eqS_noise}
\end{equation}
where $R$ is the responsivity, $A$ is the device (channel) area in cm$^2$, $B$ is the bandwidth, $q$ is the electronic charge, and $I_{\text{dark}}$ is the dark current, so that $D^*$ is obtained in Jones (cm\,Hz$^{1/2}$\,W$^{-1}$); $R$ is calculated with the total incident laser power, so that $R$ and $D^*$ are conservative values\cite{abin_wse2_res2,ReSe2avlanche,Ultrasensitive-photodetection}.
\\
Combining Eqs.~(\ref{eqS_Dstar}) and (\ref{eqS_noise}), we get:
\begin{equation}
    D^{*}=\frac{R\sqrt{A}}{\sqrt{2qI_{\text{dark}}}}
\end{equation}
We achieved a detectivity ($D^*$) of $1.37 \times 10^{12}$~Jones at an incident optical power of 1.1~nW for Ni-h injection (Figure S15(b))\cite{abin_wse2_res2,ReSe2avlanche}. It should be noted that the shot-noise-limited detectivity is an upper estimate, as it neglects other noise contributions such as thermal, 1/f, and generation--recombination noise\cite{howtocharecterize2Dphotodetctors}. However, for an avalanche photodetector, shot noise is the dominant noise source at high frequencies\cite{analysisofavalanchenoise,Ultrasensitive-photodetection}. 
\subsection{Section 16: Reproducibility and device-to-device variability}
\begin{figure}[H]
    \centerline{\includegraphics[scale=1]{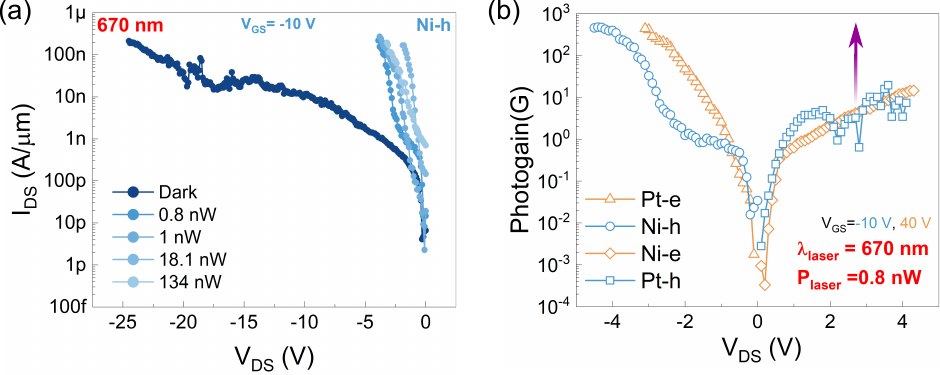}}
    \caption*{Figure S16: (a) Output characteristics of a similar Ni/WSe$_2$/Pt AFET with $L_{\text{ch}} \approx 0.76\ \mu\text{m}$ during avalanche under 670 nm laser illumination in the Ni-h configuration. (b) Variation of photogain ($G$) with $V_{\text{DS}}$ under 0.8 nW (670 nm) laser illumination for all injection configurations of the same AFET.}
\end{figure}
To check reproducibility and to understand device-to-device variability of the avalanche process, we studied the optical response of a similar AFET ($L_{\text{ch}} \approx 0.76\ \mu\text{m}$), which is plotted in Figure S16(a). 
The abrupt increase in current indicates that the avalanche effect is reproducible in another device. Figure S16(b) shows the variation of photogain ($G$) as a function of $V_\text{DS}$ for 0.8 nW (670 nm) laser illumination; the purple arrow indicates the increase in $G$ with increasing $V_\text{DS}$. It can also be seen that, like the device reported in the main text, this device exhibits the highest photogain for the Ni-h ($G_{\text{max}}\approx 470$) and Pt-e ($G_{\text{max}}\approx 440$) cases, about 20--30 times higher than for the Pt-h ($G_{\text{max}}\approx 20$) and Ni-e ($G_{\text{max}}\approx 15$) cases.

\subsection{Section 17: Determining the ionization coefficient ($\alpha$) from the multiplication factor ($M$)} 
Assume that avalanche multiplication occurs in a junction $0\le x \le L$. Now, the ionization coefficient $\alpha$ can be determined from the multiplication factor in the following way. 
\\
The relationship between $M$ and $\alpha$ for an electron-initiated avalanche can be written as\cite{Channel-Length-Modulated,miller1955avalanche}:
\begin{equation}
1-\frac{1}{M}
=
\int_{0}^{L}
\alpha_{\text{e}}(E)
\exp\left[
-\int_{0}^{x}
\left(
\alpha_{\text{e}}(E)-\alpha_{\text{h}}(E)
\right)
\,dx'
\right]
dx
\end{equation}
To solve the above equation, certain assumptions have to be made. 
As commonly done for 2D-material-based avalanche devices\cite{Channel-Length-Modulated}, we assume that $\alpha_{\text{e}} \approx \alpha_{\text{h}}$ for the studied range of electric fields\cite{mckay1954avalanche}; the extracted $\alpha_{\text{e,h}}$ are therefore effective coefficients. Under this assumption, the above equation becomes:
\begin{equation}
1-\frac{1}{M}
=
\int_{0}^{L}
\alpha_{\text{e}}(E)
\,dx
\end{equation}
Second, we assume that the electric field ($E$) is constant throughout the multiplication region; this makes $\alpha_{\text{e}}$ independent of $x$, so the equation becomes:
\begin{equation}
\alpha_{\text{e}}=\frac{1}{L}\left(1-\frac{1}{M}\right) \label{eqS_alpha_e}
\end{equation}
For a hole-initiated avalanche, the relation becomes:
\begin{equation}
\alpha_{\text{h}}=\frac{1}{L}\left(1-\frac{1}{M}\right) \label{eqS_alpha_h}
\end{equation}
Since $1-1/M<1$, Eqs.~(\ref{eqS_alpha_e}) and (\ref{eqS_alpha_h}) bound $\alpha_{\text{e,h}}$ by $1/L$. In this work, $\alpha_{\text{e,h}}$ was calculated from these equations using the measured $M$ only, and the Shockley model was fitted to the rising part of $\alpha_{\text{e,h}}$ ($1.1<M<10$). Since the electric field is in practice enhanced near the injecting contact, the uniform-field assumption yields a field-averaged, effective value of $\alpha_{\text{e,h}}$ over the channel.
\subsection{Section 18: Ionization coefficients for the Pt-e case}
As with Ni-h, $\alpha_{\text{e}}$ was calculated from the measured $M$ and fitted with the Shockley model where it rises ($1.1<M<10$). Because the Pt-e current shows no clear saturation plateau (Section 24), $\alpha_{\text{e}}$ for this case is an effective value that may include injection and trap-filling contributions.
\begin{figure}[H]
    \centerline{\includegraphics[scale=1]{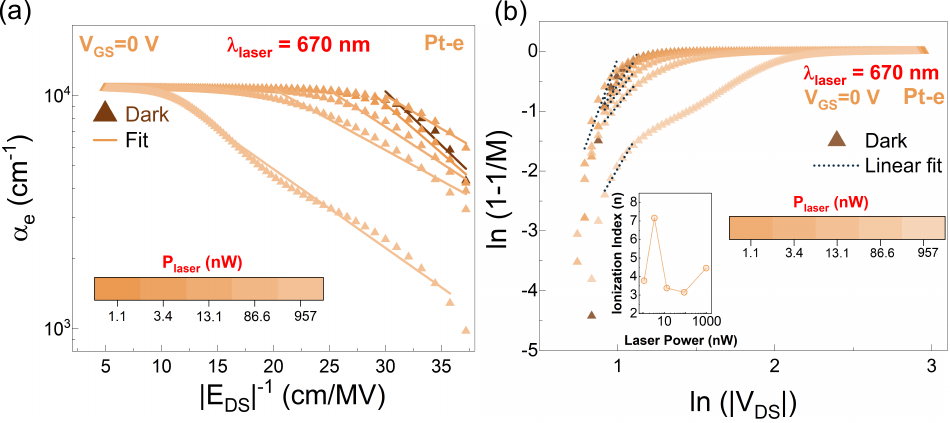}}
    \caption*{Figure S17: (a) Electron ionization coefficient ($\alpha_{\text{e}}$), calculated from the measured $M$, as a function of the inverse of the electric field ($1/E_{\text{DS}}$) for increasing laser powers (0--957 nW) for the Pt-e case; solid lines are Shockley fits over the rising part ($1.1<M<10$). (b) $\ln\left(1 - \frac{1}{M}\right)$ vs. $\ln(\vert{}V_{\text{DS}}\vert{})$ as a function of laser power; the slope of each curve gives the ionization index ($n$), which is plotted in the inset as a function of laser power for the Pt-e case.}
\end{figure}
\subsection{Section 19: Ratio of ionization coefficients under dark conditions}
\begin{figure}[H]
    \centerline{\includegraphics[scale=0.5]{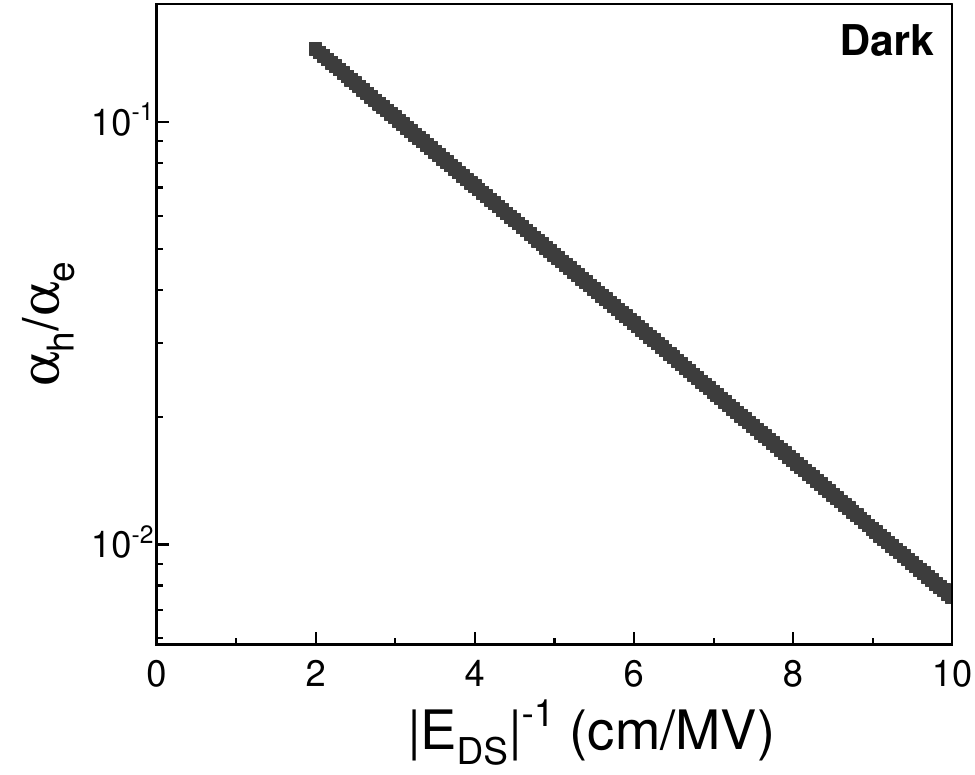}}
    \caption*{Figure S18: Ratio of the hole and electron ionization coefficients, $\alpha_{\text{h}}/\alpha_{\text{e}}$, under dark conditions as a function of the inverse of the electric field ($1/E_{\text{DS}}$), calculated from the Shockley fit parameters of the Ni-h and Pt-e cases (Figure 4b of the main text).}
\end{figure}
The ratio was calculated as $\alpha_{\text{h}}/\alpha_{\text{e}}=(\alpha_{\text{h}}^{\infty}/\alpha_{\text{e}}^{\infty})\exp\left[-(\beta_{\text{h}}-\beta_{\text{e}})/E_{\text{DS}}\right]$, using the dark Shockley parameters of Figure 4b. In the field range measured for the Ni-h case ($1/E_{\text{DS}}\approx4.0$--$6.2$~cm/MV), $k=\alpha_{\text{h}}/\alpha_{\text{e}}\approx0.03$--$0.07$.

\subsection{Section 20: Calculation of mean free path ($\lambda_{\text{e,h}}$)} 
From the Shockley model\cite{Shockley_model_alpha}, the coefficient $\beta_{\text{e,h}}$ is given by:
\begin{equation}
    \beta_{\text{e,h}}=\frac{E_{\text{ie,ih}}}{q\lambda_{\text{e,h}}}
\end{equation}
where $q$ is the electronic charge, $\lambda_{\text{e,h}}$ are the optical-phonon mean free paths for electrons and holes, respectively\cite{Shockley_model_alpha}, and $E_{\text{ie,ih}}$ are the impact-ionization threshold energies for electrons and holes, given by\cite{anderson1972threshold} \begin{equation*} E_{\text{ih}}=E_g\left[1+\frac{m_{\text{h}}^{*}}{m_{\text{h}}^{*}+m_{\text{e}}^{*}}\right],\qquad E_{\text{ie}}=E_g\left[1+\frac{m_{\text{e}}^{*}}{m_{\text{h}}^{*}+m_{\text{e}}^{*}}\right], \end{equation*} where $E_g=1.24$~eV is the band gap of WSe$_2$\cite{abin_wse2_res2}, and $m_{\text{e}}^{*}=0.46\,m_0$ and $m_{\text{h}}^{*}=0.42\,m_0$ are the electron and hole effective masses\cite{Achieving-a-Noise-Limit-with-a-Few-layer-WSe2-Avalanche}. This gives $E_{\text{ie}}=1.89$~eV and $E_{\text{ih}}=1.83$~eV. 
\begin{figure}[H]
\centerline{\includegraphics[scale=0.6]{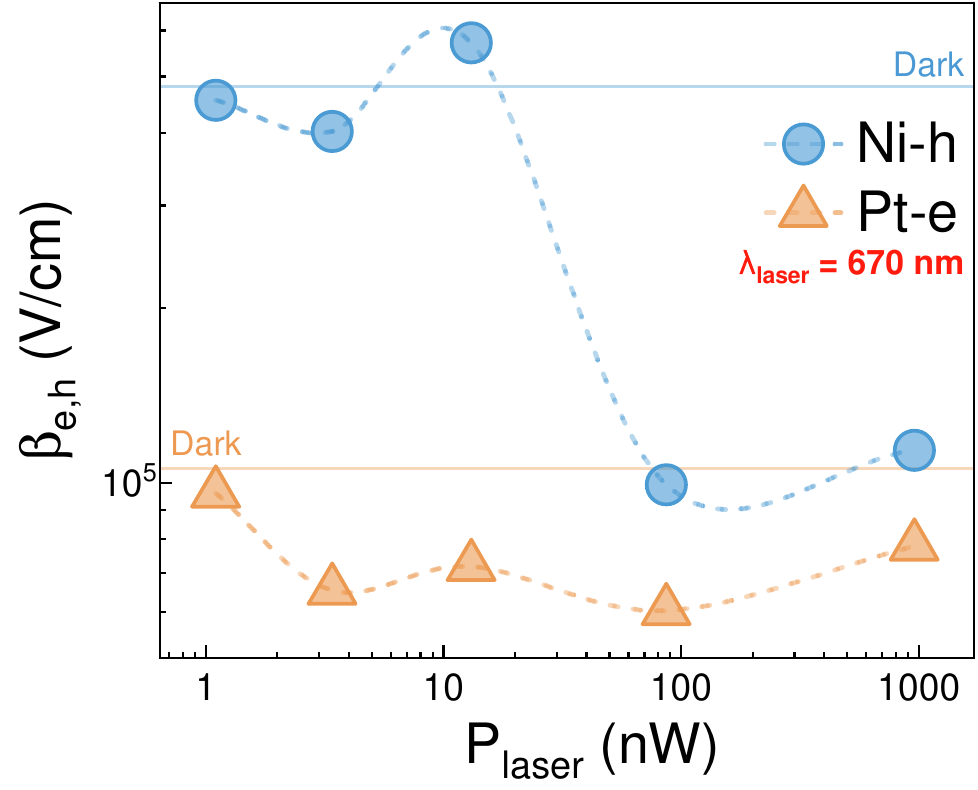}}
\caption*{Figure S19: Shockley parameter $\beta_{\text{e,h}}$ as a function of laser power (1.1--957 nW) for the Pt-e and Ni-h cases under 670 nm laser illumination; horizontal lines mark the dark values. The corresponding mean free paths are shown in Figure 4c of the main text.}
\end{figure}
Using the values of $\beta_{\text{e,h}}$ in Figure S19, we obtain $\lambda_{\text{e}}=178$~nm and $\lambda_{\text{h}}=38.2$~nm under dark conditions; their variation with laser power is shown in Figure 4c of the main text.
\\
\begin{table}[htbp]
\caption*{Table S2: Electron optical-phonon mean free path ($\lambda_{\text{e}}$) for different materials\cite{Achieving-a-Noise-Limit-with-a-Few-layer-WSe2-Avalanche}}
\centering
\renewcommand{\arraystretch}{1.4}
\setlength{\tabcolsep}{10pt}
\begin{tabular}{cc}
\toprule
\textbf{Material} & $\boldsymbol{\lambda_{\text{e}}}$ (nm) \\
\midrule
Si &  7.4 \\
Hg$_{0.7}$Cd$_{0.3}$Te &  17.4\\
WSe$_2$\cite{Achieving-a-Noise-Limit-with-a-Few-layer-WSe2-Avalanche} & 123 \\ WSe$_2$ (our case) & 178 \\
\bottomrule
\end{tabular}
\label{TableS2}
\end{table}
\subsection{Section 21: Comparison of $\alpha_{\text{e,h}}^{\infty}$ with varying laser power} 
\begin{figure}[H]
\centerline{\includegraphics[scale=0.6]{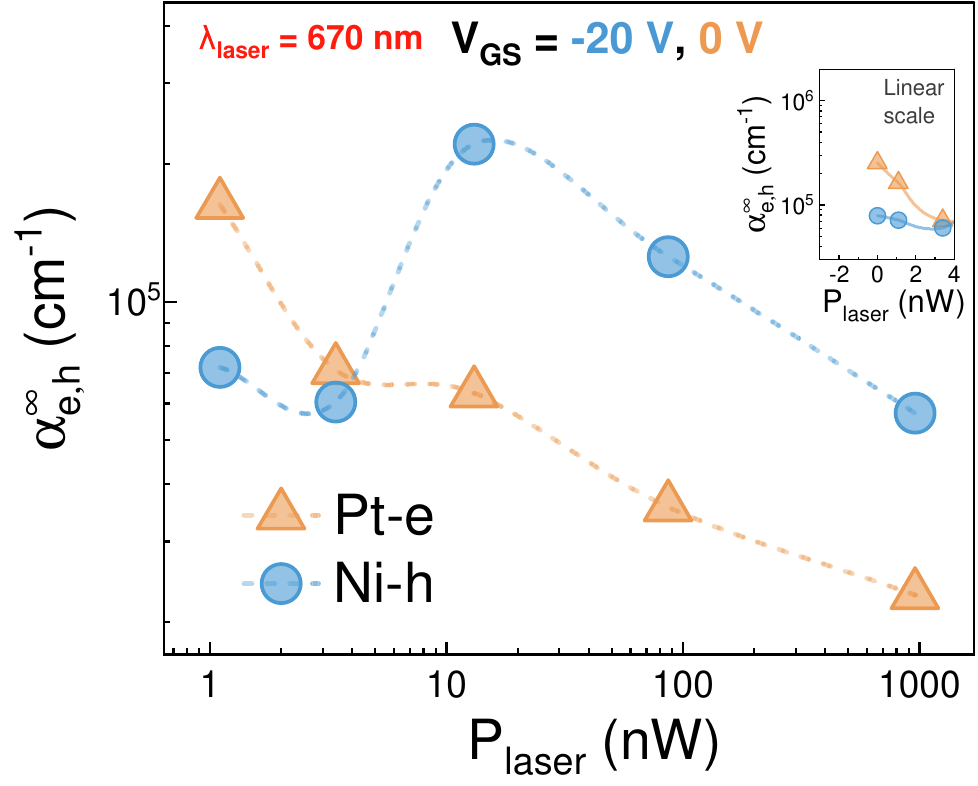}}
\caption*{Figure S20: Extracted ionization coefficient at infinite electric field ($\alpha_{\text{e,h}}^{\infty}$) as a function of laser power (1.1--957 nW) for the Pt-e and Ni-h cases. Inset: the same data with the x-axis on a linear scale, including the dark (0 nW) values.}
\end{figure}

\subsection{Section 22: Benchmarking against commercial APDs}
\begin{table}[H]
\centering
\caption*{Table S3: Benchmarking of our work against commercially available APDs}
\label{tab:benchmark}
\begin{tabularx}{\textwidth}{XXXXXX}
\hline
Channel material & $|V_{\text{cr}}|$ (V) & Responsivity (A/W) & Photogain & Wavelength of operation & Ref. \\
\hline
WSe$_2$ & \textbf{18$-$41} & ${\sim} \mathbf{10^2}$ & ${\sim} \mathbf{10^3}$ & \textbf{Visible} & \textbf{This work} \\
Si & 180$-$500 & ${\sim}$20$-$50 & 40$-$100 & Visible$-$NIR & a \\
InGaAs & 55$-$65 & 0.8$-$9 & ${\sim} 30$ & NIR & a \\
\hline
\end{tabularx}
\end{table}
\footnotesize
a: Values for the Si APDs are taken from the Hamamatsu Si APD selection guide (responsivity at the typical operating gain)\cite{hamamatsu_siapd_guide}; values for the InGaAs APDs are from Hamamatsu Photonics\cite{hamamatsu_apd}.
\normalsize

\subsection{Section 23: Benchmarking against 2D-material-based APDs}
\begin{table}[H] 
\small
\caption*{Table S4: Performance benchmarking of recent 2D-material-based avalanche photodetectors}
\label{tab:benchmarking_new}
\setlength{\tabcolsep}{4pt}

\begin{tabular}{
    >{\centering\arraybackslash\hspace{0pt}}p{1.3cm} 
    >{\centering\arraybackslash\hspace{0pt}}p{1.5cm} 
    >{\centering\arraybackslash\hspace{0pt}}p{0.9cm} 
    >{\centering\arraybackslash\hspace{0pt}}p{0.9cm} 
    >{\centering\arraybackslash\hspace{0pt}}p{1.5cm} 
    >{\centering\arraybackslash\hspace{0pt}}p{1.2cm} 
    >{\centering\arraybackslash\hspace{0pt}}p{0.6cm} 
    >{\centering\arraybackslash\hspace{0pt}}p{0.85cm} 
    >{\centering\arraybackslash\hspace{0pt}}p{0.8cm} 
    >{\centering\arraybackslash\hspace{0pt}}p{0.7cm} 
    >{\centering\arraybackslash\hspace{0pt}}p{0.6cm} 
    >{\centering\arraybackslash\hspace{0pt}}p{0.6cm} 
    >{\centering\arraybackslash\hspace{0pt}}p{1.3cm} 
    >{\centering\arraybackslash\hspace{0pt}}p{0.9cm} 
}
\toprule[0.3pt]
Contact-\allowbreak{}Channel-\allowbreak{}Contact&Geometry&$M_{\text{max}}$\allowbreak{}(dark)&$G_{\text{max}}$&$R_{\text{max}}$\allowbreak{}(A/W) @$P_{\text{laser}}$& $D_{\text{max}}^*$ (Jones)&$L_{\text{ch}}$\allowbreak{}($\mu$m)&$|V_{\text{cr}}|$ (dark) (V)&$\lambda_{\text{laser}}$ (nm)& n&$V_{\text{GS}}$\allowbreak{}inv-\allowbreak{}ariant $V_{\text{cr}}$&Temp.&Ref \\
\midrule
Al-\allowbreak{}InSe-\allowbreak{}Al&Lat. SJAFET&${\sim}10^{2}$&${\sim}10^{2}$&${\sim}6\times10^{-3}$ (26.5\allowbreak{}mW/cm$^2$)&$-$&2&50&543&1.3&N&RT&\cite{An-Atomically-Layered-InSe-Avalanche-Photodetector}  \\
\arrayrulecolor{gray!50}
\midrule[0.01pt]
Au-BP\allowbreak{}(Au NPs)-\allowbreak{}Au&Lat. SJAD&${\sim}10^{1}$&${\sim}10^{2}$&160 (0.77 nW)&$-$&7&3.2&520&4.6&N&RT&\cite{BPavalanchepaper} \\
\midrule[0.01pt]
Au-\allowbreak{}MoS$_2$-\allowbreak{}Au&Lat. SJAFET&${\sim}10^{1}$&${\sim}10^{1}$&${\sim}10^{7}$(37 pW)&${\sim}10^{16}$&2&49.5&520&30&N&RT&\cite{Ultrasensitive-photodetection} \\
\midrule[0.01pt]
Pt-\allowbreak{}WSe$_2$-\allowbreak{}Ni&Lat. SJAFET&${\sim}10^{2}$&${\sim}10^{5}$&${\sim}10^{-1}$\allowbreak{}(500 fW)&$-$&5&25&520&$-$&N&RT&\cite{Achieving-a-Noise-Limit-with-a-Few-layer-WSe2-Avalanche} \\
\midrule[0.01pt]
Au-\allowbreak{}InSe-\allowbreak{}Graphene&Lat. SJAD&${\sim}10^{5}$&${\sim}10^{6}$ &${\sim}10^{6}$\allowbreak{}(70.7 fW)&${\sim}10^{13}$&2&13.1&520&$-$&N&100K*&\cite{Bilateral-Geiger-mode-avalanche-in-InSe-Schottky-photodiodes} \\
\midrule[0.01pt]
Ni-\allowbreak{}ReSe$_2$-\allowbreak{}Ni&Lat. SJAFET&${\sim}10^3$&${\sim}10^{2}$&${\sim}10^{4}$ (57 pW)&${\sim}10^{13}$&8&2.1&658&38.8&N&RT&\cite{ReSe2avlanche} \\
\midrule[0.01pt]
Au-\allowbreak{}WSe$_2$-\allowbreak{}MoS$_2$-\allowbreak{}Au&Ver. hetero-\allowbreak{}junction AFET&${\sim}10$&${\sim}10$&${\sim}10^{-3}$\allowbreak{} (70 W/\allowbreak{}cm$^2$)&$-$& 10&6.5&532&11.3&N&RT&\cite{MoS2WSe2HSavalanche} \\
\midrule[0.01pt]
Pt-\allowbreak{}WSe$_2$\allowbreak{}(FL)-\allowbreak{}WSe$_2$\allowbreak{}(ML)-\allowbreak{}Pt&Ver. hetero-\allowbreak{}junction AD&${\sim}10^2$&${\sim}10^2$&$-$&$-$&11.7&1.6&532&$-$&N&RT&\cite{RT-lowthresold-wse2_stepwise} \\
\midrule[0.01pt]
Au-\allowbreak{}WSe$_2$-\allowbreak{}WS$_2$-\allowbreak{}Au&Ver. hetero-\allowbreak{}junction AFET&${\sim}10$&${\sim}10^2$&${\sim}10^2$ (0.012 mW/\allowbreak{}cm$^2$)&${\sim}10^{12}$&41&8.5&532&$-$&Y&RT&\cite{WSe2_Ws2_heterojunction} \\
\midrule[0.01pt]
Pt-\allowbreak{}WSe$_2$-\allowbreak{}Ni&Lat. SJAFET&${\sim}10^{5}$&${\sim}10^{3}$&${\sim}10^2$(1.1 nW)&${\sim}10^{12}$&0.93&40.95&670&4.1&Y&RT&\textbf{This work} \\
\arrayrulecolor{black!100}
\bottomrule[0.3pt]
\end{tabular}

\vspace{4pt} 
\parbox{\linewidth}{
\textit{*Optical data were reported at room temperature; dark data are reverse-bias values at 100 K. \\RT: Room temperature; SJAFET: Schottky Junction AFET; SJAD: Schottky Junction Avalanche Diode; AD: Avalanche Diode; N: Not Shown; Y: Shown; Lat.: Lateral; Ver.: Vertical; NP: Nanoparticle.}}
\end{table}
\normalsize
\subsection{Section 24: Robustness of $M_{\text{max}}$ and $V_{\text{cr}}$ to the choice of the $I_{\text{DS,sat}}$ window}
The multiplication factor is defined relative to the junction saturation current, $M = I_{\text{DS}}/I_{\text{DS,sat}}$, where $I_{\text{DS,sat}}$ is taken as the mean dark current over a window of $V_{\text{DS}}$ before the onset of multiplication (Section 10). Because this window has to be chosen, we examined how the extracted parameters depend on it. For each configuration, the analysis was repeated with four different $I_{\text{DS,sat}}$ windows (W$_1$, the window used in this work, and three alternatives, W$_2$--W$_4$), all lying before the onset of multiplication. Unlike the other three configurations, Pt-e does not show a clear saturation plateau, so all four of its windows were chosen from the relatively flat shoulder that precedes the steep rise in current. We attribute the absence of a plateau to deep electron traps at the Pt--WSe$_2$ interface, consistent with the sharp drop in the Pt-e photogain under illumination (Figure 3d of the main text). The resulting $M_{\text{max}}$ and $|V_{\text{cr}}|$ are shown in Figure S21.

$|V_{\text{cr}}|$ is unchanged to within 0.01~V for all four configurations, since it is set by the bias at which $M$ diverges rather than by the value of $I_{\text{DS,sat}}$. $M_{\text{max}}$ varies by at most a factor of $\sim$3 between windows (Ni-h and Pt-e) and by less than 20\% for Pt-h and Ni-e, which is small compared with the differences of up to three orders of magnitude between the configurations. The ordering Ni-h $>$ Pt-e $>$ Pt-h $\approx$ Ni-e is therefore preserved for every window, and the conclusions drawn in the main text do not depend on the choice of the $I_{\text{DS,sat}}$ window.

\begin{figure}[H]
\centerline{\includegraphics[scale=1]{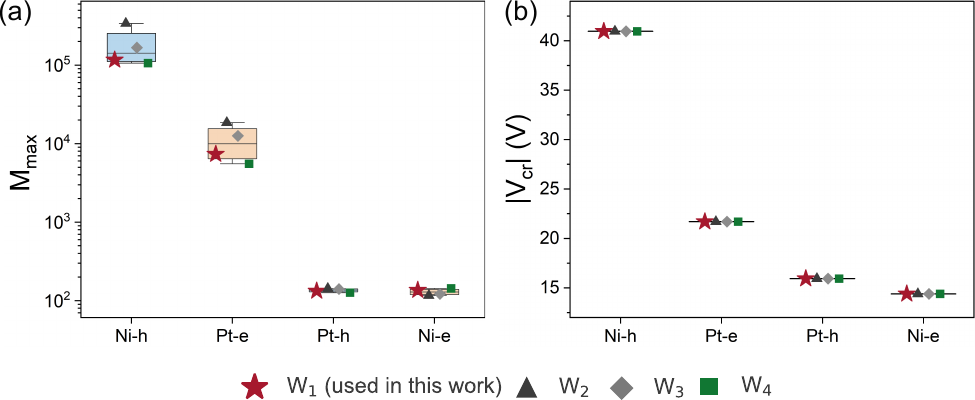}}
\caption*{Figure S21: Dependence of (a) the maximum multiplication factor ($M_{\text{max}}$) and (b) the critical voltage ($|V_{\text{cr}}|$) on the choice of the $I_{\text{DS,sat}}$ window for the four injection configurations under dark conditions. Boxes span the values obtained with the four windows W$_1$--W$_4$ (W$_1$: window used in this work): Ni-h $-15$ to $-10$, $-10$ to $-8$, $-12$ to $-10$ and $-14$ to $-12$~V; Pt-e $-2.5$ to $-2.0$, $-2.0$ to $-1.5$, $-2.25$ to $-1.75$ and $-2.5$ to $-2.25$~V; Pt-h 2 to 4, 1.5 to 3, 2 to 3 and 3 to 4~V; Ni-e 2 to 4, 1 to 3, 1.5 to 3.5 and 2.5 to 4~V (listed in the order W$_1$, W$_2$, W$_3$, W$_4$).}
\end{figure}

\newpage
\bibliography{references}